\documentclass[12pt]{article}

\usepackage[utf8]{inputenc}
\usepackage[T1]{fontenc}
\usepackage{amsmath, amssymb}
\usepackage{geometry}
\usepackage{booktabs}
\usepackage{array}
\usepackage{hyperref}
\usepackage{graphicx}
\usepackage{caption}
\usepackage{subcaption}
\usepackage{xcolor}
\usepackage{bm}
\usepackage{natbib}
\usepackage{tikz}
\usepackage{threeparttable}
\usepackage{multirow}

\usepackage{amsthm}
\newtheorem{theorem}{Theorem}
\newtheorem{lemma}{Lemma}
\newtheorem{corollary}{Corollary}
\newtheorem{conjecture}{Conjecture}
\newtheorem{definition}{Definition}

\newcommand{\DOF}{\mathrm{DOF}}
\newcommand{\tiling}[1]{$(#1)$}

\begin{document}

\title{Deployability and Classification of Kirigami Structures\\
Derived from Archimedean Tilings}

\author{
  Yuya Suzuki$^{1}$ \and Takashi Yoshino$^{2,*}$
}

\date{
  $^{1}$Graduate School of Science and Engineering, Toyo University, Kawagoe, Japan\\
  $^{2}$Department of Mechanical Engineering, Toyo University,\\
  Kujirai 2100, Kawagoe 350-8585, Japan\\[4pt]
  $^{*}$Corresponding author: \texttt{tyoshino@toyo.jp}\\[6pt]
  15 October 2026
}

\maketitle

\begin{abstract}
Deployable kirigami---sheets with periodic cuts that unfold via rigid-body
motions of their constituent polygons---are of growing interest as
mechanical metamaterials, but most work has treated the square lattice.
We study deployable kirigami derived from all eleven Archimedean
tilings. Our central result relates deployability to the vertex coordination
number $k$: the tile-adjacency graph of an Archimedean tiling contains a
3-cycle if and only if $k=3$. For $k=3$ every vertex therefore forces a rigid
3-cycle, which blocks deployment via edge cuts alone unless isolated vertices
are introduced or polygons are removed; for $k\ge 4$ this obstruction is
absent. For $k=5$ a parity argument on vertex matchings shows that isolated
vertices or polygon removal must occur at every vertex. For $k=6$ the fully
hinged linkage deploys through a periodic mode although its Maxwell index
is zero. On this basis we classify all eleven
tilings into four groups and give a theoretical account of seventeen kirigami
structures, at least one for each tiling and all confirmed by physical
models and computed deployment paths, two shown in detail. We also introduce a naming
rule for kirigami chain structures and show that $k$ constrains which of four
design-process types are available for each parent tiling.
\end{abstract}

{\raggedright\textbf{Keywords:} kirigami, Archimedean tilings, deployability, 3-cycle theorem,
Maxwell counting, mechanical metamaterials\par}

\section{Introduction}
\label{sec:intro}

Kirigami---the art of cutting and folding paper---has become a productive paradigm
in mechanical engineering and materials science.
Deployable kirigami are periodic flat sheets in which selected edges are cut so
that the remaining rigid-polygon links can open from a compact (folded) state into
an expanded (deployed) state through translations and rotations, without changing
the shape or connectivity of individual polygons~\citep{Zhai2021}.
Such structures have been exploited for stretchable electronics~\citep{Blees2015},
soft actuators~\citep{Rafsanjani2018}, programmable shape
morphing~\citep{Choi2019}, and acoustic or optical
metasurfaces~\citep{ChoiWJ2019}.

The theoretical foundation was established primarily for the square lattice
\tiling{4,4,4,4}.
\citet{Choi2019} introduced an inverse-design framework
based on angle-sum constraints to programme shape from kirigami tessellations,
and \citet{Chen2020} derived the minimum number of links that preserves the
rigidity and connectivity of quad kirigami, showing that connectivity and
degrees of freedom undergo percolation transitions under random cuts.
\citet{Liu2021} proved that deployable kirigami exist for
all seventeen wallpaper groups and~\citep{Liu2022} extended the concept to
quasicrystalline tilings, eliminating 3-cycles by adding expansion tiles,
by removing tiles, or by connecting tiles along a Hamiltonian cycle.
Their tile removal method---taking out one type of tile, such as one
rhombus type of the Penrose tiling or all squares of the Ammann--Beenker
tiling---is the quasicrystalline counterpart of the polygon removal that
underlies two of our design types (Types~C and~D, introduced below).
\citet{Dang2021} established a unified theorem for quadrilateral kirigami
on topologies ranging from the plane to the torus.
\citet{Castle2014,Castle2016} formulated rules for cutting, removing and
adding material in sheets carrying a honeycomb lattice, producing
three-dimensional shapes through lattice defects of nonzero Gaussian
curvature.
\citet{Dudte2023} recast cut-induced negative space as four-bar
linkages, reducing compatibility to a linear-algebraic framework.
Despite these advances, a systematic treatment covering all Archimedean tilings has
been lacking: no unified geometric principle has been identified that governs
deployability across the full range of vertex configurations.

The present paper fills this gap by both establishing a theoretical framework
and applying it to classify and construct kirigami structures across all eleven
Archimedean tilings.
We prove the \emph{$k$-value theorem}: in an Archimedean tiling, a forced
3-cycle exists in the tile-adjacency graph if and only if the vertex
coordination number is $k=3$.
Combining this result with an odd-parity lemma, we classify all eleven
Archimedean tilings according to the designs that $k$ rules out, and
identify four qualitatively distinct design-process types (A--D) whose
availability is constrained by $k$.
In Types~A and~B no polygon is removed and edges are cut; in Type~A every
tile is hinged at each of its vertices, whereas Type~B leaves some tiles
unhinged at some vertices (isolated vertices).  In Type~C a polygon family, or one orbit of a polygon
type, is removed before the edges are cut; in Type~D polygons are removed
and no edge is cut, the remaining tiles being joined only at vertices
(Section~\ref{sec:designtypes} gives the precise definitions).
For each tiling and design type the classification records whether a design
is ruled out, has been constructed, or remains open (Table~\ref{tab:classification}).
Seventeen kirigami structures spanning all four types are constructed and
confirmed by physical models, at least one for each of the eleven tilings;
the deployment path of every structure is computed, and is shown in detail
for the design for $(3,12,12)$ and for the design of largest magnification.
We further prove an \emph{odd-parity lemma} showing that for any uniform
tiling with odd $k$, every vertex requires either an isolated vertex
(Type~B) or polygon removal (Type~C or D), so that Type~A is confined to
even~$k$; for the three $k=5$
tilings we characterise the available design types by the local adjacency
pattern of even-edged polygons.

Our approach combines theoretical classification with constructive
verification.
The $k$-value theorem and the odd-parity lemma provide \emph{necessary
conditions}, with Maxwell counting as a supplementary diagnostic, that
partition all eleven Archimedean tilings into four groups.
For the resulting structures, deployment is demonstrated by physical
models and by deployment paths computed for every structure; for two of them
the full path is presented, including
the evolution of the periodic unit cell and the absence of overlap
(Section~\ref{sec:paths}); the porosity and magnification factor are
evaluated at the maximal-area configuration.
The paper is organised as follows.
Section~\ref{sec:theory} develops the theoretical framework and classification.
Section~\ref{sec:results} presents the seventeen kirigami structures, their
design types and the computed deployment paths.
Section~\ref{sec:discussion} discusses implications and open questions.

\section{Classification Theory}
\label{sec:theory}

\subsection{Rigid-linkage model and deployability conditions}

Following \citet{Demaine2007}, we adopt the following definitions.

\begin{definition}[Kirigami structure]
\label{def:kirigami}
A \emph{kirigami structure} is an infinite periodic tiling of convex polygons,
called \emph{links} (the tiles of the parent tiling after cutting), joined only at vertices, called \emph{joints}.
Cutting an edge means that the two polygons sharing that edge are no longer
constrained to keep that edge length fixed; they remain connected only through
shared vertices.
\end{definition}

\noindent\textit{Hinge conventions.}
A \emph{hinge} (joint) is an ideal pin joint at a vertex $V$ of the parent
tiling that connects two tiles incident to $V$: it fixes the relative position
of their corners at $V$ (two scalar constraints) and leaves their relative
rotation free.  Throughout, we assume that
(H1)~a hinge connects two tiles that are consecutive around $V$, i.e.\ that
shared an edge incident to $V$ before cutting---it is the material bridge
left at one end of a cut edge; and
(H2)~each tile takes part in at most one hinge at each of its vertices, so
that the hinges at $V$ join disjoint pairs of tiles.
A corner hinged to both of its neighbours would pin three tiles at a single
point; such multiple joints are excluded from the designs considered here.
Assumption~(H2) is what makes the hinges at a vertex a matching of the tiles
around it, on which the odd-parity lemma (Section~\ref{sec:parity}) rests.

\begin{definition}[Isolated vertex]
\label{def:isolated}
Let $V$ be a vertex of a link $T$.  $V$ is an \emph{isolated vertex of $T$}
if $T$ takes part in no hinge at $V$; we then also say that $T$ is
\emph{inactive} at~$V$.  A vertex of the tiling at which no hinge remains,
so that it is an isolated vertex of every tile incident to it, is called a
\emph{released vertex}.
\end{definition}

\noindent Being isolated is thus a property of a tile at a vertex: at a
single tiling vertex some tiles may be hinged while others are inactive.
In the chain notation of Section~\ref{sec:naming}, the index $p$ of a link
counts isolated vertices of that link.

\begin{definition}[Deployable]
\label{def:deployable}
A kirigami structure is \emph{deployable} if there exists a continuous
one-parameter family of configurations---from the compact (folded) to the
deployed state---in which each link moves as a planar rigid body and all
remaining joint constraints are satisfied throughout the motion.
\end{definition}

\begin{definition}[Chain]
\label{def:chain}
A \emph{chain} is a closed sequence of links connected at joint vertices,
forming a rigid-linkage loop that encloses a pore of the deployed structure.
\end{definition}

With this model in place, three conditions are commonly invoked in
discussing deployability:

\begin{enumerate}
  \item \textbf{3-cycle condition} \citep{Liu2021,Liu2022}.
        The tile-adjacency graph (vertices = tiles, edges = shared edges)
        contains no 3-cycle (triangle).
        \citet{Liu2021,Liu2022} state this condition for the graph of
        hinged tiles; in the fully hinged linkage defined below, every pair
        of edge-adjacent tiles is hinged, and the two graphs coincide.
  \item \textbf{Maxwell count} \citep{Maxwell1864,Calladine1978,Chen2020}.
        For $N$ rigid links (tiles) joined by $H$ hinges, each hinge being
        a pin joint that connects two links at one shared vertex, the
        Maxwell--Calladine index
        \begin{equation}
          \DOF \equiv m - s = 3N - 3 - 2H
          \label{eq:maxwell}
        \end{equation}
        equals the number $m$ of internal mechanisms minus the number $s$
        of states of self-stress.
        A deployment motion requires $m\ge 1$, so $\DOF\ge 1$ is necessary
        only when $s=0$; a symmetric linkage that carries states of
        self-stress can be mobile even when $\DOF\le 0$.
  \item \textbf{Angle-sum (contractibility) condition} \citep{Choi2019}.
        In the deployed state, the tile angles that meet at a common
        vertex in the compact state must sum to $2\pi$, so that the
        deployed pattern can be contracted back to a gap-free,
        non-overlapping tiling.
        For a pattern obtained by cutting a given tiling this holds by
        construction; the condition constrains the geometry of generalised
        (non-regular) patterns, as in the inverse design
        of~\citet{Choi2019}.
\end{enumerate}

Each term of~\eqref{eq:maxwell} has a direct mechanical meaning: each link
contributes three planar rigid-body degrees of freedom (two translational and
one rotational), each hinge imposes two scalar constraints (the relative
position of the shared vertex), and three global degrees of freedom are
subtracted to fix the overall translation and rotation of the assembly.
For an infinite periodic structure with $N$ links and $H$ hinges
\emph{per unit cell} we use the \emph{per-cell index}
\begin{equation}
  \DOF = 3N - 2H .
  \label{eq:maxwellcell}
\end{equation}
In a finite patch of $n$ unit cells, \eqref{eq:maxwell} equals $n\,\DOF$ up
to boundary terms, so $\DOF$ is the index per cell in the bulk.
For the periodic structure itself, the count depends on the boundary
conditions imposed on the unit cell~\citep{GuestHutchinson2003}.
\begin{itemize}
  \item \emph{Lattice vectors fixed.}  The unknowns are the positions and
    orientations of the $N$ links, $3N$ in total, subject to $2H$ constraints.
    Of the three rigid-body motions of the plane only the two translations
    are compatible with fixed lattice vectors; a rigid rotation would rotate
    the lattice vectors as well.  Hence
    $m_0 - s_0 = 3N - 2H - 2 = \DOF - 2$, where $m_0$ counts periodic
    mechanisms other than the two translations and $s_0$ periodic states of
    self-stress.  In particular, anchoring one reference link removes its
    rotation as well as its translation; since a rigid rotation is not an
    admissible motion here, the rotation of the reference link relative to
    the lattice is a genuine internal coordinate and must not be removed.
  \item \emph{Lattice vectors free.}  The four components of the two
    lattice vectors become additional unknowns, of which one combination
    is the rigid rotation of the whole structure; the remaining three are
    the macroscopic strains of the unit cell.  Hence
    $m_\varepsilon - s_\varepsilon = \DOF + 1$, where $m_\varepsilon$ now
    includes modes that deform the unit cell.
\end{itemize}
For example, the fully hinged linkage of the triangular lattice discussed
below (kagome linkage; $N=2$, $H=3$, $\DOF=0$), in its fully open
(untwisted kagome) configuration, has $m_0=1$ and $s_0=3$ with the lattice
vectors fixed, and $m_\varepsilon=1$, $s_\varepsilon=0$ with them
free~\citep{GuestHutchinson2003}.  The numbers $m$ and $s$ depend on the
configuration, whereas their difference does not.
A repetitive structure cannot be simultaneously statically and kinematically
determinate~\citep{GuestHutchinson2003}, and periodic linkages with
$\DOF\le 0$ can still deploy through modes that exploit states of
self-stress or deformation of the unit
cell~\citep{GuestHutchinson2003,Lubensky2015}.
We therefore use~\eqref{eq:maxwellcell} as a measure of how strongly a
linkage is constrained, not as a criterion for deployability.

The natural reference linkage of a tiling is its \emph{fully hinged
linkage}: every shared edge is cut, and the two tiles that shared it remain
joined by a single hinge at one end of that edge, so that $H=E$, the number
of edges per unit cell.  We stress that a \emph{cut} does not slit the
material apart: following Definition~\ref{def:kirigami}, it releases the
edge connection, leaving the two tiles joined at most at one shared vertex.
With $V$ vertices per unit cell, $E=kV/2$, and Euler's relation on the
torus, $V-E+N=0$, gives $N=(k/2-1)V$, so that
\begin{equation}
  \DOF_{\text{full}} = 3N - 2E = \frac{(k-6)\,V}{2}.
  \label{eq:maxwellfull}
\end{equation}
The index of the fully hinged linkage per vertex is thus fixed by $k$ alone: negative
for $k\le 5$ and zero for $k=6$.
A periodic linkage with $\DOF=0$ is a \emph{Maxwell lattice} in the sense
of~\citet{Lubensky2015}.  We avoid calling such a linkage \emph{isostatic}: a zero index fixes only
the difference $m-s$, and $m$ and $s$ depend on the configuration.  For the
$k=6$ linkage, the fully open (untwisted kagome) configuration has $m_0=1$
and $s_0=3$~\citep{GuestHutchinson2003}, whereas the intermediate (twisted
kagome) configurations have no periodic mechanism besides the translations
($m_0=0$, $s_0=2$); their single mode with the lattice vectors free is a
uniform dilation of the unit cell, which is the deployment
motion~\citep{Lubensky2015}.
Releasing a hinge entirely, so that two adjacent tiles are no longer joined
at all, raises $\DOF$ by two.
Since the hinges at a vertex form a matching of the tiles around it
(Section~\ref{sec:parity}), $H=E$ requires a perfect matching at every
vertex; the fully hinged linkage therefore exists only for even~$k$.
For odd $k$, $\DOF_{\text{full}}$ is thus a formal value obtained by setting
$H=E$, but for every $k$ it bounds the index from below: a design in which
every shared edge is cut has at most one hinge per edge, $H\le E$, and hence
$\DOF\ge\DOF_{\text{full}}$.

These conditions are not equivalent.  Violation of the 3-cycle condition
forces a rigid tripod at the shared vertex, and this purely combinatorial
condition is the one on which the classification below rests
(Section~\ref{sec:mainresult}).
The sign of the Maxwell index~\eqref{eq:maxwellfull} is also fixed by $k$, but it
neither forbids nor guarantees motion: the fully hinged linkages of
$(4,4,4,4)$---the rotating-square mechanism~\citep{Grima2000}---and of
$(3,6,3,6)$ have $\DOF<0$ yet deploy, and that of the triangular lattice
($k=6$), with $\DOF=0$, is the kagome linkage of corner-sharing triangles,
which deploys through a mode in which alternate triangles rotate in
opposite directions~\citep{GuestHutchinson2003,Lubensky2015}.
For the triangular lattice the 3-cycle condition is satisfied: the
tile-adjacency graph is bipartite (upward- and downward-pointing triangles
form a 2-colouring, so no odd cycle exists).
The angle-sum condition, finally, holds by construction for every pattern
cut from a tiling and plays no role in the classification below.
Table~\ref{tab:prior} summarises the deployability of tilings treated
explicitly in prior work, with the reason for each case.

\begin{table}[h]
\centering
\caption{Deployability of selected tilings.  $^\dagger$Result established in the present work.}
\label{tab:prior}
\begin{tabular}{llc>{\raggedright\arraybackslash}p{0.36\textwidth}}
\toprule
Tiling & Symbol & Deployable? & Reason \\
\midrule
Square lattice       & $(4,4,4,4)$     & \textbf{Yes} &
  Standard quad kirigami; no 3-cycle. \\
Kagome lattice       & $(3,6,3,6)$     & \textbf{Yes} &
  Bipartite tile-adjacency graph; no 3-cycle. \\
Honeycomb            & $(6,6,6)$       & \textbf{No}  &
  Forced 3-cycle at every vertex;
  not deployable without isolated vertices or polygon removal. \\
Honeycomb (modified) & $({\bar 6},6,6)$ & \textbf{Yes}$^\dagger$ &
  Removing one of the three hexagon orbits opens the 3-cycle at each
  vertex into a path; the remaining hexagons form the chain
  $[\{6,1\}^6]$ (Type~C). \\
Triangular lattice   & $(3,3,3,3,3,3)$ & \textbf{Yes} &
  Fully hinged linkage has $\DOF=0$ (Maxwell lattice); deploys as the kagome
  linkage of rotating triangles~\citep{GuestHutchinson2003}. \\
\bottomrule
\end{tabular}
\end{table}

\subsection{The vertex coordination number $k$}

\begin{figure}[htbp]
\centering
 \includegraphics[width=0.8\textwidth]{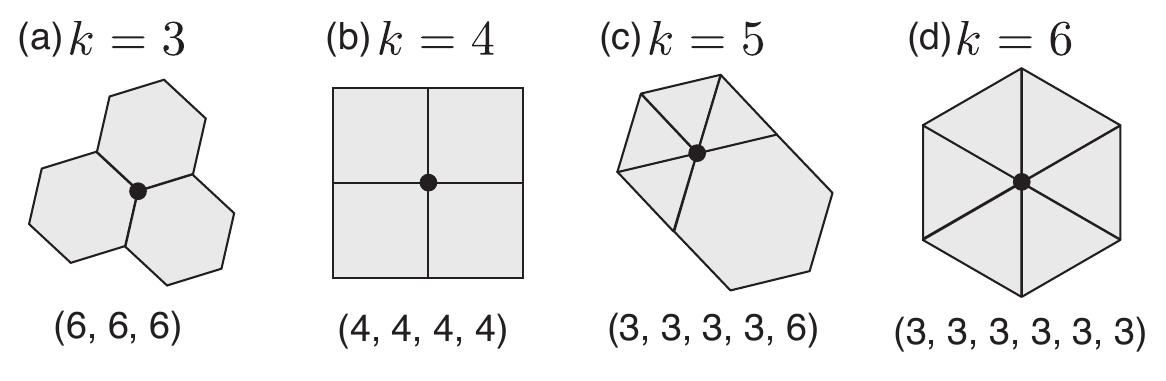}
\caption{Local tile arrangement at a vertex (filled circle) for each value
of the vertex coordination number~$k$.  The $k$ tiles meeting at the vertex
are arranged cyclically; each consecutive pair shares one edge.
Representative Archimedean tilings are indicated below each panel.}
\label{fig:kvertex}
\end{figure}

A planar tiling is said to be \emph{uniform} (or 1-uniform) if its symmetry
group acts transitively on the vertices; equivalently, every vertex has the
same vertex configuration (the same cyclic sequence of polygon types meeting at
it).
We denote a uniform tiling by its vertex configuration $(n_1,n_2,\dots,n_k)$,
the numbers of sides of the polygons met in cyclic order around a vertex;
for example, $(3,12,12)$ has one triangle and two dodecagons at each vertex.
The eleven Archimedean tilings are precisely the uniform tilings of the plane
by regular convex polygons~\citep{GrunbaumShephard1987}.
Following the convention of \citet{GrunbaumShephard1987}, we use the term
\emph{Archimedean} inclusively to cover all eleven tilings, including the
three regular (Platonic) tilings $(3,3,3,3,3,3)$, $(4,4,4,4)$, and $(6,6,6)$
alongside the eight semi-regular tilings.
For a uniform tiling, every vertex has the same
coordination number $k$: the number of tiles meeting at each vertex, i.e.\ the
length of the vertex configuration.
The tiles around any vertex are arranged in a cyclic ($k$-cycle) fashion, with
each consecutive pair sharing an edge; since the $k$ tiles contribute exactly
$k$ edges at the vertex, $k$ equals the degree of the vertex in the
1-skeleton (edge graph) of the tiling.
This \emph{vertex coordination number} $k$ (equivalently, the vertex degree
of the tiling graph) is therefore a global combinatorial invariant of the
tiling; for the eleven Archimedean tilings it takes values in $\{3,4,5,6\}$.
Figure~\ref{fig:kvertex} illustrates the local tile arrangement at a vertex
for each of these four values.

\subsection{Main result: $k$-value and 3-cycles}
\label{sec:mainresult}

\begin{theorem}[$k$-value and 3-cycle equivalence]
\label{thm:kvalue}
In an Archimedean tiling (a uniform, edge-to-edge tiling of the plane by
regular polygons),
\[
  \text{the tile-adjacency graph contains a 3-cycle}
  \;\iff\; k = 3.
\]
\end{theorem}

\begin{proof}
We use two elementary facts about edge-to-edge tilings by convex polygons.
(F1)~Two distinct tiles meet in the empty set, a single common vertex, or a
single common edge.
(F2)~If two tiles containing a vertex $V$ share an edge $e$, then $e$ is
incident to~$V$: otherwise their intersection, being convex, would contain
the convex hull of $e$ and $V$, which is not contained in $e$.  Hence, among
the $k$ tiles arranged cyclically around $V$, only \emph{consecutive} tiles
share an edge.

\medskip
\noindent\textbf{($k=3 \Rightarrow$ forced 3-cycle).}
Suppose $k=3$.  At any vertex $V$, three tiles $T_1, T_2, T_3$ are arranged
cyclically: $T_1$--$T_2$, $T_2$--$T_3$, and $T_3$--$T_1$ each share an edge.
Hence $\{T_1, T_2, T_3\}$ forms a 3-cycle in the tile-adjacency graph.
Since $k=3$ at every vertex, such 3-cycles are ubiquitous.

\medskip
\noindent\textbf{($k\ge 4 \Rightarrow$ no 3-cycle).}
Suppose that $T_1, T_2, T_3$ form a 3-cycle, and let
$e_{ij}=T_i\cap T_j$, which is an edge by~(F1).
We show that the tiling then has a vertex with $k=3$; this is impossible
when $k\ge4$.
Two cases arise, according to whether the three tiles have a common point.

\smallskip
\noindent\textit{Case (i): $T_1\cap T_2\cap T_3\neq\emptyset$.}
Here $T_1\cap T_2\cap T_3=e_{12}\cap e_{13}$.  The edges $e_{12}$ and
$e_{13}$ are distinct edges of $T_1$ (an edge belongs to exactly two tiles),
so they meet in a single vertex~$V$, which is common to all three tiles.
By~(F2) the three tiles are pairwise consecutive in the cyclic arrangement
of the $k$ tiles at~$V$, which is possible only if $k=3$.

\smallskip
\noindent\textit{Case (ii): $T_1\cap T_2\cap T_3=\emptyset$.}
This case occurs in $(3,12,12)$, where the three dodecagons surrounding
a triangle are pairwise edge-adjacent but have no common vertex.
The edges $e_{12}$, $e_{23}$, $e_{31}$ are now pairwise disjoint.
The union $U=T_1\cup T_2\cup T_3$ of three compact convex sets that
intersect pairwise but have empty triple intersection is homotopy
equivalent, by the nerve theorem~\citep{Borsuk1948}, to the boundary of a
triangle, i.e.\ to a circle.  Hence $U$ is not simply connected: its
complement has a bounded connected component~$R$ (the region enclosed
by~$U$), whose closure is a union of tiles of the tiling.
The boundary $\partial R$ lies in $\partial T_1\cup\partial T_2\cup\partial T_3$
and meets all three boundaries (the union of two of the tiles, which meet
along an edge, is contractible and encloses no region).  Points in the
relative interior of $e_{ij}$ are interior points of $T_i\cup T_j$, so
following $\partial R$ one passes from $\partial T_i$ to $\partial T_j$ only
through an endpoint of $e_{ij}$.  Therefore $\partial R$ consists of three
polygonal chains $c_i\subset\partial T_i$ joined at three corners
$P_{12}, P_{23}, P_{31}$, where $P_{ij}$ is an endpoint of $e_{ij}$; since
$c_i\cap c_j\subset T_i\cap T_j\cap\partial R=\{P_{ij}\}$, $\partial R$ is a
simple polygon.

Let $\alpha_i(P)$ denote the interior angle of $T_i$ at its vertex $P$.
At the corner $P_{ij}$, which does not belong to the third tile, the
interior angle of $R$ is
$\beta_{ij}=2\pi-\alpha_i(P_{ij})-\alpha_j(P_{ij})$.
Every other vertex of the polygon $\partial R$ is a vertex $P$ of a single
tile $T_i$ in the interior of the chain $c_i$, where the interior angle of
$R$ is $2\pi-\alpha_i(P)>\pi$ by convexity of $T_i$.
If there are $m$ such vertices, the angle sum of the simple
$(m+3)$-gon $\partial R$ is $(m+1)\pi$, so
\begin{equation}
  \beta_{12}+\beta_{23}+\beta_{31}
  = (m+1)\pi-\sum_{P}\bigl(2\pi-\alpha_i(P)\bigr)\;\le\;\pi,
  \label{eq:anglesum-upper}
\end{equation}
with equality only if $m=0$.
On the other hand, the angle $\beta_{ij}$ is filled by the tiles of
$\overline{R}$ incident to $P_{ij}$; there is at least one such tile, and
every regular polygon has interior angles of at least $\pi/3$.
Hence $\beta_{ij}\ge\pi/3$ and
$\beta_{12}+\beta_{23}+\beta_{31}\ge\pi$.
Together with~\eqref{eq:anglesum-upper}, this forces $m=0$ and
$\beta_{ij}=\pi/3$ for each corner, filled by exactly one tile, which must be
an equilateral triangle.  Each corner $P_{ij}$ is therefore incident to
exactly three tiles ($T_i$, $T_j$, and the triangle), i.e.\ $k=3$ at $P_{ij}$.
(Since $m=0$, each chain $c_i$ is a single edge and $R$ is itself one
triangular tile; this is precisely the configuration of $(3,12,12)$.)

In both cases the tiling has a vertex with $k=3$, which contradicts
$k\ge4$.  Hence no 3-cycle exists when $k\ge 4$.
\end{proof}

The regularity of the tiles enters the proof only through the lower bound
$\alpha\ge\pi/3$ on interior angles in Case~(ii), the edge-to-edge
property through (F1), (F2) and the fact that the tiles filling the
angle~$\beta_{ij}$ have a vertex at~$P_{ij}$, and the uniformity of the
tiling only through the value of $k$ at the vertices $V$ and $P_{ij}$.
The same argument therefore gives the following statement for tilings that
are not uniform.

\begin{corollary}
\label{cor:regular}
In any edge-to-edge tiling of the plane by regular polygons, the
tile-adjacency graph contains a 3-cycle if and only if some vertex has
$k=3$.  Every 3-cycle either consists of the three tiles around such a
vertex or surrounds a single triangular tile whose three vertices all have
$k=3$.
\end{corollary}

For the eleven Archimedean tilings, Theorem~\ref{thm:kvalue} can also be
checked directly.
In the four tilings with even $k$ the tile-adjacency graph is bipartite,
so it contains no odd cycle at all: the two classes are the two colours of
the checkerboard in $(4,4,4,4)$, the up- and down-pointing triangles in
$(3,3,3,3,3,3)$, the triangles and the hexagons in $(3,6,3,6)$, and the
squares and the remaining tiles (triangles and hexagons) in $(3,4,6,4)$.
In the four tilings with $k=3$ every vertex carries a 3-cycle of
Case~(i); in $(3,12,12)$ there are in addition the 3-cycles of Case~(ii),
formed by the three dodecagons around each triangle.

Two immediate consequences follow.  First, an Archimedean tiling with
$k\ge 4$ has no 3-cycle in its tile-adjacency graph and is therefore a
candidate for deployable kirigami.
A tiling with $k=3$ is non-deployable via edge cuts that leave no
isolated vertex; forced 3-cycles must be broken either by polygon removal (Type~C)
or by introducing isolated vertices on selected links
(Type~B, available for $(6,6,6)$ and $(4,8,8)$).
Second, the case $k=6$ (triangular lattice $(3,3,3,3,3,3)$) is special:
the tile-adjacency graph contains no 3-cycle, and the fully hinged linkage
has zero index, $\DOF=0$ by~\eqref{eq:maxwellfull} (the unit cell has $N=2$
triangles and $H=E=3$ hinges).
The per-cell count alone would predict no motion; nevertheless this
linkage---the kagome linkage of corner-sharing triangles---deploys through
a mode in which alternate triangles rotate in opposite directions and the
unit cell expands isotropically~\citep{GuestHutchinson2003,Lubensky2015}.
It is the Type~A design $[\{3,0\}^6]$ of Table~\ref{tab:kirigami}, and
alternating polygon removal (Type~D) yields the same linkage.
The case $k=6$ thus differs from $k=3$ not by an obstruction but by the way
the motion arises: through a periodic mode that the scalar count does not
capture.

Across the four values $k\in\{3,4,5,6\}$ four distinct design processes
arise, referred to as Types~A through D and defined precisely in
Section~\ref{sec:designtypes}; the correspondence between $k$ and the
types is many-to-many.  Briefly: Types~A and B use all polygon
families as links without removal (in Type~A every tile is hinged at each
of its vertices, so that the linkage is a fully hinged linkage; Type~B
contains isolated vertices);
Type~C removes a polygon family (or one orbit within a polygon type)
and then applies cuts; Type~D removes polygons without
any edge cuts (available for $k=4$ and $k=6$ tilings, and also for the
$k=5$ tilings $(3,3,3,3,6)$ and $(3,3,4,3,4)$).
The remainder of this section establishes which types each $k$-value
admits, and why.

\subsection{Odd-parity constraint and its design-type implications}
\label{sec:parity}

The $k$-value theorem guarantees that $k=5$ tilings are free of forced 3-cycles,
but it does not account for the appearance of isolated vertices or
polygon removal (Type~C) in $k=5$ designs.  The following lemma explains
why one of the two is needed at every vertex, through a parity argument on
vertex matchings.

\begin{lemma}[Odd-parity constraint]
\label{lem:parity}
In a uniform planar tiling with odd coordination number $k$, under the
hinge conventions~\textup{(H1)} and~\textup{(H2)},
every chain structure must, at every vertex $V$, either
\begin{enumerate}
  \item[\textup{(i)}] leave at least one tile inactive at $V$, i.e.\ make
        $V$ an isolated vertex of that tile \textup{(Type B)}, or
  \item[\textup{(ii)}] remove at least one of the tiles meeting there
        \textup{(Type C if further cuts are needed, or Type D if not)}.
\end{enumerate}
\end{lemma}

\begin{proof}
At each vertex $V$, the $k$ tiles $T_1,\ldots,T_k$ are arranged cyclically,
with shared edges $e_1,\ldots,e_k$ (where $e_i$ is the edge between $T_i$ and
$T_{i+1 \bmod k}$).  Consider the cycle graph $C_k$ whose vertices are the
tiles $T_i$ and whose edges are the shared edges $e_i$.
By~(H1), a joint at $V$ connects two tiles that are consecutive around
$V$: a joint between $T_i$ and $T_{i+1}$ corresponds to the edge $e_i$ of
$C_k$.  By~(H2), each tile takes part in at most one joint at $V$.  The set
of joints at $V$ is therefore a \emph{matching} in $C_k$.

A matching in $C_k$ has at most $\lfloor k/2\rfloor$ edges and so covers at
most $2\lfloor k/2\rfloor$ of the $k$ tiles.
When $k$ is odd, $2\lfloor k/2\rfloor = k-1$, so at least one tile $T_j$
takes part in no joint at $V$.  That tile must either carry an
isolated vertex at $V$ (outcome~(i), Type~B) or be removed from the
tiling entirely (outcome~(ii), Type~C or D).
\end{proof}

\begin{corollary}
\label{cor:typeA}
A Type~A design, in which every tile is hinged at each of its vertices,
exists only if $k$ is even; it is then a fully hinged linkage.  In
particular, no Archimedean tiling with $k=3$ or $k=5$ admits a Type~A
design.
\end{corollary}

\begin{proof}
For odd $k$ the lemma leaves an inactive tile at every vertex, which is an
isolated vertex in a cut-only design.  For even $k$, a design without
isolated vertices has a perfect matching of $C_k$ at every vertex, hence
$k/2$ joints per vertex and $H=kV/2=E$ hinges per unit cell, one on every
shared edge.
\end{proof}

\medskip
\noindent\textit{Remark.}
A tile is called \emph{inactive} at $V$ if it takes part in no joint
there, i.e.\ if $V$ is an isolated vertex of that tile.
The lemma gives the lower bound of one inactive tile per vertex, attained by
a maximum matching.  For $k=5$ a maximum matching consists of two joints
joining four of the five tiles, leaving exactly one tile inactive; a vertex
with a single joint leaves three tiles inactive, and a vertex with no joint
(a released vertex) leaves all five inactive.  The number of inactive tiles at a $k=5$ vertex is
thus always odd.
Which tile is left inactive under a maximum matching is a design choice;
the case study of Section~\ref{sec:k5cases} examines how this choice
interacts with the polygon types at each vertex.

\medskip
For $k=5$ this means that \emph{every} vertex of the parent tiling imposes
the parity constraint.  A cut-only design resolves it by accepting isolated
vertices, and is therefore of Type~B (Corollary~\ref{cor:typeA}); a Type~C (or Type~D) design resolves it by removing a polygon
family, thereby reducing the effective coordination number.
Which resolution is geometrically feasible depends on the polygon composition
at each vertex (Section~\ref{sec:k5cases}).

\subsection{Maxwell counting and parity resolution for $k=5$ tilings}
\label{sec:maxwell}
\label{sec:k5cases}

For the three $k=5$ Archimedean tilings, the $k$-value theorem guarantees
the absence of 3-cycles.  We first evaluate the Maxwell index and then
apply the odd-parity lemma (Section~\ref{sec:parity}) to characterise the
available design types for each tiling.

For any $k=5$ tiling the fully hinged linkage does not exist: by the
odd-parity lemma, the hinges at each vertex form a matching of at most two
pairs, so a cut-only design has $H\le 2V$, whereas $E=5V/2$.  At least
$V/2$ connections per unit cell must therefore be released entirely, and
with $N=3V/2$ the index of any cut-only design satisfies
\[
  \DOF = 3N - 2H \;\ge\; \tfrac{9}{2}V - 4V = \tfrac{1}{2}V \;>\; 0 .
\]
With the lattice vectors free, $m_\varepsilon\ge m_\varepsilon-s_\varepsilon
=\DOF+1\ge V/2+1$, so any such design has at least one mechanism, possibly
only infinitesimal; whether it extends to a finite deployment is a separate
question.
The Maxwell count thus imposes no restriction beyond the parity constraint.
For $(3,3,3,4,4)$ and $(3,3,4,3,4)$, letting $q$ be the number of squares
per unit cell ($2q$ triangles, $N=3q$, $E=5q$, $V=2q$), the fully hinged
count~\eqref{eq:maxwellfull} gives
\[
  \DOF_{\text{full}} = 3\cdot 3q - 2\cdot 5q = -q,
\]
while any cut-only design has $H\le 4q$ and hence $\DOF\ge q$.

\begin{quote}\small
\textit{Remark.}
Maxwell counting is neither necessary nor sufficient for the deployability
of periodic linkages (Section~\ref{sec:theory}).  A positive index does not
guarantee a continuous rigid-body deployment motion, as additional geometric
constraints (e.g.\ compatibility of hinge rotations around a closed chain)
can over-constrain the motion, while symmetric linkages with non-positive
index may still move.  A constructive sufficiency proof---showing that each cut pattern
in Table~\ref{tab:kirigami} admits such a motion---remains an open problem
(see Section~\ref{sec:limitations}).  The physical models in
Figure~\ref{fig:practical} provide empirical evidence that the predicted motions
are achievable with real thin-sheet materials, and the deployment path of
every design is computed numerically (Section~\ref{sec:paths}).
\end{quote}

\subsubsection*{Tiling $(3,3,3,3,6)$: four triangles and one hexagon per vertex}

Letting $h$ denote the number of hexagons per unit cell ($8h$ triangles,
$N=9h$, $V=6h$, and $E=15h$, comprising $6h$ triangle--hexagon and $9h$
triangle--triangle edges):
\[
  \DOF_{\text{full}} = 3\cdot 9h - 2\cdot 15h = -3h,
\]
while any cut-only design has $H\le 12h$ and hence $\DOF\ge 3h$.

At every vertex, four triangles $T$ and one hexagon $H$ are arranged
cyclically in the pattern $T$--$T$--$T$--$T$--$H$.
Label the tiles $T_1,T_2,T_3,T_4,H$ in cyclic order.
The maximum matching $\{T_1T_2,\,T_3T_4\}$ on $C_5$ joins the four
triangles in two pairs and leaves the hexagon $H$ as the inactive tile at
this vertex; the alternative maximum matchings leave one of the triangles
inactive instead.

\textbf{Type~B resolution (theoretical).}  A cut-only design keeps
every tile, so at each vertex one tile---the hexagon or one of the
triangles---must be inactive there, carrying an isolated vertex
(Lemma~\ref{lem:parity}, outcome~(i)).
Since a tile may be pinned at some of its vertices and inactive at others,
the inactive role can pass from tile to tile between neighbouring vertices
(for instance, the hexagon inactive at some of its six vertices and a
triangle at the others).
Whether these local choices can be made consistently with the lattice
periodicity, so that every tile remains a chain link, has not been
determined, and no Type~B structure has been realised for this tiling
(Conjecture~\ref{conj:consecutive}(i)).

\textbf{Type~C resolution.}  Remove all hexagons.  The residual tiling
consists of triangles only, which form the chain
$[\{\{3,1\},\{3,0\}^2\}^6]$ (Table~\ref{tab:kirigami}); the $p=1$ in
each $\{3,1\}$ link marks the triangle vertex on the boundary of the
removed hexagonal pore.

\textbf{Type~D resolution.}  A separate Type~D design exists for
$(3,3,3,3,6)$ via removal of a selected triangle sub-family
(notation $({\bar 3},{\bar 3},3,{\bar 3},6)$, Table~\ref{tab:kirigami}
No.~3): three of the four triangle positions at each vertex are removed,
leaving one triangle and one hexagon per former vertex, which form
the chain $[\{\{6,0\},\{3,0\}\}^2]$ without any further cuts.
This realisation falls outside the scope of the odd-parity lemma's
``one inactive tile per vertex'' framework, as three tiles per vertex
are removed; it is consistent with the lemma's
case~(ii) interpreted more broadly as polygon-family removal.

\subsubsection*{Tiling $(3,3,3,4,4)$: three triangles and two squares per vertex}

At every vertex, the cyclic arrangement is $T$--$T$--$T$--$S_1$--$S_2$ (where
$S$ denotes a square).

By the lemma, every vertex carries at least one inactive tile, and under a
maximum matching exactly one.
Here, unlike in $(3,3,4,3,4)$ below, the two squares are \emph{consecutive}
in the cyclic order: they share the edge $e_4$, and the squares of the
tiling form edge-connected strips.
The local matching analysis by itself does not decide which tile is to be
inactive at each vertex; whether these local choices can be made
consistently with the global periodicity, so that every tile functions as a
chain link, is a global question.
No Type~B structure has been found for this tiling
(none of the identified structures in Table~\ref{tab:kirigami} for
$(3,3,3,4,4)$ is of Type~B), but neither has one been excluded:
\textbf{whether Type~B is available for $(3,3,3,4,4)$ remains open}.
Type~C (removal of the square family) is the only resolution realised.
The square-removed structure yields the chain
$[\{\{4,1\},\{3,0\}^2,\{3,1\},\{3,0\}^2\}^2]$,
in agreement with Table~\ref{tab:kirigami}.

\begin{quote}\small
\textit{Remark.}
The local parity argument does not exclude a Type~B design for
$(3,3,3,4,4)$; we only observe that none has been found.
Deciding the question---for instance, by determining whether the constraint
graph $\mathcal{G}$ (Section~\ref{sec:parity-general}) is 2-colourable for
this tiling---remains an open problem.
\end{quote}

\subsubsection*{Tiling $(3,3,4,3,4)$: three triangles and two squares per vertex,
alternating arrangement}

The vertex pattern here is $T$--$T$--$S$--$T$--$S$ (squares separated
by triangles).
The two squares are now \emph{non-consecutive}, so the unmatched tile
under a maximum matching can be assigned to either square without forcing
an adjacent pair of unmatched tiles.
Isolated vertices on alternating squares are therefore compatible with the
lattice periodicity.

\textbf{Type~B resolution (theoretical).}  The squares take the role
of the inactive tile: each square is pinned at some of its vertices and
carries isolated vertices ($p\ge 1$) at the others, the inactive square
alternating between the two squares from vertex to vertex, while the
triangles are pinned at every vertex.
Whether such an assignment can be completed periodically has not been
determined; no Type~B structure has been realised for this tiling
(Conjecture~\ref{conj:consecutive}(ii)).

\textbf{Type~C resolution.}  Removing one family of squares (those playing
the role of the ``unmatched'' tile) yields the chain
$[\{\{4,0\},\{3,0\},\{3,1\}\}^4]$ (Table~\ref{tab:kirigami}).

\textbf{Type~D resolution.}  Because each vertex carries exactly two squares
and these are non-consecutive, the squares of this tiling already meet one
another only at vertices, one at each of their four corners.
Removing the entire triangle family, denoted
$({\bar 3},{\bar 3},4,{\bar 3},4)$, therefore leaves a vertex-connected
network of squares---the four-membered chain $[\{4,0\}^4]$---without any
edge cut, and closing the pores recovers the parent tiling.
This structure coincides with the one obtained from $(4,4,4,4)$ by direct
edge cuts (Table~\ref{tab:kirigami}): the snub square tiling is precisely
the configuration of the rotating-square mechanism at rotation angle
$\theta = 30^\circ$, at which each rhombic pore---of side length~$1$ and
interior angles $2\theta = 60^\circ$ and $120^\circ$---is exactly filled by
two unit equilateral triangles.
The two routes consequently yield identical metrics, evaluated at the fully
deployed state $\theta = 45^\circ$ where the pores become unit squares
($\phi = 0.500$, $M = 2.000$).
The same kirigami thus arises from two distinct parent tilings, by cutting
in one case and by polygon removal in the other.

\medskip
\noindent\textbf{Summary.}
The contrast between $(3,3,3,4,4)$ (consecutive even-polygon pair; only
Type~C realised) and $(3,3,4,3,4)$ (non-consecutive; Types~C and D
realised, Type~B not excluded) suggests that within $k=5$ tilings the
availability of the \emph{cut-based} design types may be governed by a
second invariant: the \emph{adjacency pattern of the even-edged polygons}
at each vertex.  We state this as a conjecture:

\begin{conjecture}[consecutive/non-consecutive criterion]
\label{conj:consecutive}
Among the three $k=5$ Archimedean tilings, the availability of
Type~B design is determined by the local arrangement of the even-edged
polygons at each vertex:
\begin{enumerate}
  \item[\textup{(i)}] If only one even-edged polygon is present per vertex
        (as in $(3,3,3,3,6)$, where each vertex carries a single hexagon),
        a Type~B design exists.
  \item[\textup{(ii)}] If two even-edged polygons are present per vertex and
        are \emph{non-consecutive} in the cyclic order (as in $(3,3,4,3,4)$,
        where the two squares are separated by triangles), a Type~B
        design exists.
  \item[\textup{(iii)}] If two even-edged polygons are present per vertex and
        are \emph{consecutive} (as in $(3,3,3,4,4)$, where the two squares
        are adjacent), no Type~B design exists.
\end{enumerate}
\end{conjecture}

\begin{quote}\small
\textit{Remark.}
The conjecture is supported, but not proven, by the case analyses above:
no Type~B structure has been realised for any of the three tilings, and
none has been excluded.  Whether such a criterion extends to all uniform
planar tilings with $k=5$ is a further open problem (see
Section~\ref{sec:parity-general}).
Type~D, which involves no cuts, is governed by a separate condition---that
the tiles surviving removal meet only at vertices---and is available for
$(3,3,4,3,4)$ (all triangles removed) and $(3,3,3,3,6)$ (a triangle
sub-family removed), but not for $(3,3,3,4,4)$, whose squares and whose
triangles each remain edge-connected in strips after the other family is
removed.
\end{quote}

\subsection{Classification of all eleven Archimedean tilings}
\label{sec:classification}

\begin{figure}[htbp]
  \centering
  \includegraphics[width=\textwidth]{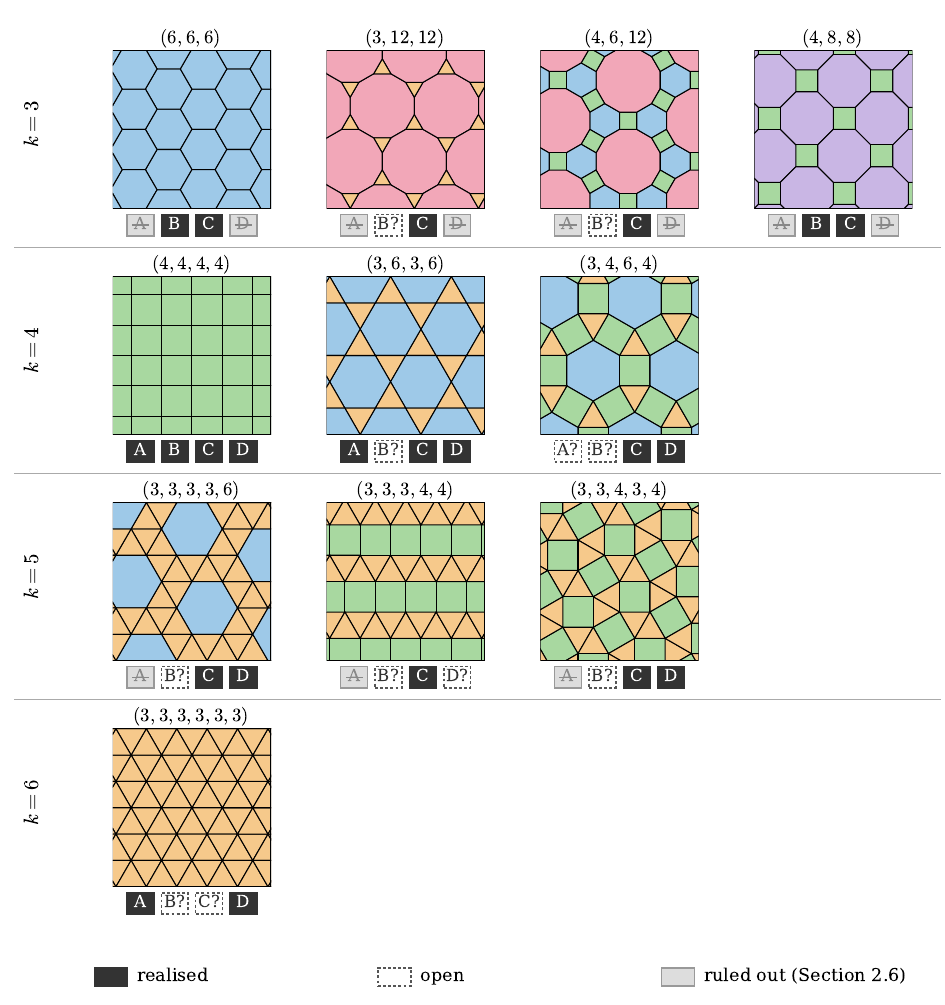}
  \caption{The eleven Archimedean tilings, grouped by the vertex
    coordination number~$k$, with the status of the four design types
    (Table~\ref{tab:classification}) under each tiling.  Tiles are coloured
    by their number of sides (triangles orange, squares green, hexagons
    blue, octagons purple, dodecagons pink); the windows are drawn at
    different scales.  Filled box: realised (Table~\ref{tab:kirigami}; for
    Type~C of $(4,4,4,4)$, the computed example of
    Section~\ref{sec:limitations});
    dashed box with ``?'': open; grey box, struck through: ruled out under
    the assumptions of Section~\ref{sec:theory}.}
  \label{fig:tilings}
\end{figure}

Table~\ref{tab:classification} summarises, for each of the eleven
Archimedean tilings and each design type, whether a design is ruled out
under the assumptions of Section~\ref{sec:theory}, has been constructed
(Table~\ref{tab:kirigami}), or remains open.
Figure~\ref{fig:tilings} shows the eleven tilings, grouped by~$k$, with
the same status for each design type.

Three exclusions follow from the results above.
By Theorem~\ref{thm:kvalue}, a $k=3$ tiling admits no design by edge cuts
alone without isolated vertices; by Lemma~\ref{lem:parity}, neither does a
$k=5$ tiling.  Type~A is therefore ruled out for odd~$k$
(Corollary~\ref{cor:typeA}).
In addition, Type~D is impossible for $k=3$.  A Type~D design keeps the
remaining tiles connected only through vertices, so no two remaining tiles
may share an edge; at a vertex with $k=3$ every two of the three tiles share
an edge, so at most one tile may remain at each vertex.  No two remaining
tiles then share even a vertex, and the remaining tiles do not form a
connected sheet.
No further exclusion is established here: every other entry is either
supported by a construction or open.

\begin{table}[h]
\centering
\begin{threeparttable}
\caption{Status of the design types for all eleven Archimedean tilings.
\checkmark: realised (structure number in Table~\ref{tab:kirigami} in parentheses);
$\times$: ruled out under the assumptions of Section~\ref{sec:theory};
?: open (neither constructed nor excluded).
Type~A consists of designs by edge cuts alone, without polygon removal, in
which every tile takes part in a hinge at each of its vertices, i.e.\ with
no isolated vertex (Definition~\ref{def:isolated}); Type~B of cut-only
designs with isolated vertices.
$\DOF_{\text{full}}$ is the Maxwell index~\eqref{eq:maxwellfull} of the
fully hinged linkage, $(k-6)V/2$; it does not by itself decide mobility,
since periodic linkages can deploy through modes that the per-cell count
does not capture (Section~\ref{sec:theory}).  For odd $k$ the fully hinged
linkage does not exist.}
\label{tab:classification}
\small
\setlength{\tabcolsep}{4pt}
\begin{tabular}{lccccccc}
\toprule
Tiling & $k$ & 3-cycles & $\DOF_{\text{full}}$
  & A & B & C & D \\
\midrule
$(6,6,6)$       & 3 & forced & $<0$
  & $\times$\tnote{a} & \checkmark\,(5) & \checkmark\,(8) & $\times$\tnote{c} \\
$(3,12,12)$     & 3 & forced & $<0$
  & $\times$\tnote{a} & ? & \checkmark\,(17) & $\times$\tnote{c} \\
$(4,6,12)$      & 3 & forced & $<0$
  & $\times$\tnote{a} & ? & \checkmark\,(13--15) & $\times$\tnote{c} \\
$(4,8,8)$       & 3 & forced & $<0$
  & $\times$\tnote{a} & \checkmark\,(6) & \checkmark\,(9, 10) & $\times$\tnote{c} \\
\midrule
$(4,4,4,4)$     & 4 & none & $<0$
  & \checkmark\,(1) & \checkmark\,(4) & \checkmark\tnote{e} & \checkmark\,(1) \\
$(3,6,3,6)$     & 4 & none & $<0$
  & \checkmark\,(3) & ? & \checkmark\,(5) & \checkmark\,(2) \\
$(3,4,6,4)$     & 4 & none & $<0$
  & ? & ? & \checkmark\,(7) & \checkmark\,(3) \\
\midrule
$(3,3,3,3,6)$   & 5 & none & --
  & $\times$\tnote{b} & ?\tnote{d} & \checkmark\,(12) & \checkmark\,(3) \\
$(3,3,3,4,4)$   & 5 & none & --
  & $\times$\tnote{b} & ?\tnote{d} & \checkmark\,(16) & ? \\
$(3,3,4,3,4)$   & 5 & none & --
  & $\times$\tnote{b} & ?\tnote{d} & \checkmark\,(11) & \checkmark\,(1) \\
\midrule
$(3,3,3,3,3,3)$ & 6 & none & $=0$
  & \checkmark\,(2) & ? & ? & \checkmark\,(2) \\
\bottomrule
\end{tabular}
\begin{tablenotes}
  \footnotesize
  \item[a] Forced 3-cycles (Theorem~\ref{thm:kvalue}); also
    Corollary~\ref{cor:typeA}.
  \item[b] Odd-parity lemma (Lemma~\ref{lem:parity} and
    Corollary~\ref{cor:typeA}).
  \item[c] At most one tile can remain at each vertex
    (Section~\ref{sec:classification}).
  \item[d] Open; Conjecture~\ref{conj:consecutive}.
  \item[e] Computed example, not in Table~\ref{tab:kirigami}: one square
    removed in every $2\times2$ block (Section~\ref{sec:limitations}).
\end{tablenotes}
\end{threeparttable}
\end{table}

The four groups are:
\begin{itemize}
  \item $k=3$ (tilings $(6,6,6)$, $(3,12,12)$, $(4,6,12)$, $(4,8,8)$):
    forced 3-cycles; non-deployable without intervention.
    Type~D is excluded.
    Polygon removal (Type~C) eliminates forced 3-cycles for all four;
    for $(3,12,12)$ it requires removing the triangles together with one
    of three dodecagon classes, which leaves a kagome linkage of
    dodecagons (Section~\ref{sec:paths}).
    For $(6,6,6)$ and $(4,8,8)$, isolated vertices ($p\ge 1$) on selected
    links additionally break forced 3-cycles, enabling Type~B designs
    without polygon removal---at alternating hexagons for $(6,6,6)$ and at
    the octagon--octagon contacts for $(4,8,8)$.
    Type~A is excluded (Corollary~\ref{cor:typeA}), so every $k=3$
    design is of Type~B or~C.
  \item $k=4$ (tilings $(4,4,4,4)$, $(3,6,3,6)$, $(3,4,6,4)$):
    no 3-cycle; designs by edge cuts in which every tile is hinged at each
    of its vertices are not excluded, and are realised for $(4,4,4,4)$ and
    $(3,6,3,6)$.
    These are the Type~A designs (Type~B is additionally realised for
    $(4,4,4,4)$).
    Alternating polygon removal without further cuts yields Type~D designs
    for $(4,4,4,4)$, $(3,6,3,6)$, and $(3,4,6,4)$.
    For $(3,4,6,4)$, removing the hexagon family instead leaves squares and
    triangles that still share edges; cutting these yields a Type~C design,
    the first of two instances of Type~C at $k=4$ in
    Table~\ref{tab:kirigami}; the second, $({\bar 3},6,{\bar 3},6)$, removes
    the triangles of $(3,6,3,6)$ and releases one third of the vertex
    contacts between the hexagons, giving structure No.~5
    (Section~\ref{sec:designtypes}).  A computed example for $(4,4,4,4)$ is
    given in Section~\ref{sec:limitations}.  At $k=4$, Type~C is optional
    rather than required.
    The Type~A designs realised here are those of $(4,4,4,4)$ and
    $(3,6,3,6)$; for $(3,4,6,4)$, which the theorem likewise admits, the
    structures constructed are of Types~C and~D.
  \item $k=5$ (tilings $(3,3,3,3,6)$, $(3,3,3,4,4)$, $(3,3,4,3,4)$):
    no 3-cycle, but by Lemma~\ref{lem:parity} every vertex requires an
    isolated vertex or polygon removal.
    Type~C designs are realised for all three.
    Type~A is excluded (Corollary~\ref{cor:typeA}); Type~B is not
    excluded for any of the three, and we conjecture that it is
    available when the even-edged polygons at each vertex are
    non-consecutive in the cyclic order, as in $(3,3,3,3,6)$ and
    $(3,3,4,3,4)$ but not in $(3,3,3,4,4)$
    (see Section~\ref{sec:k5cases}); no Type~B design has yet been
    realised.
    Polygon removal without further cuts additionally yields Type~D designs
    for $(3,3,3,3,6)$ (selected triangle sub-families) and for
    $(3,3,4,3,4)$ (the entire triangle family).
  \item $k=6$ (tiling $(3,3,3,3,3,3)$):
    the fully hinged linkage, a Maxwell lattice ($\DOF=0$), is itself
    deployable (Type~A);
    alternating polygon removal without further cuts yields the same
    linkage (Type~D).
\end{itemize}

\section{Kirigami Structures and Design Types}
\label{sec:results}

\subsection{Naming rule for kirigami chain structures}
\label{sec:naming}

\begin{figure}[htbp]
  \centering
\includegraphics[width=\textwidth]{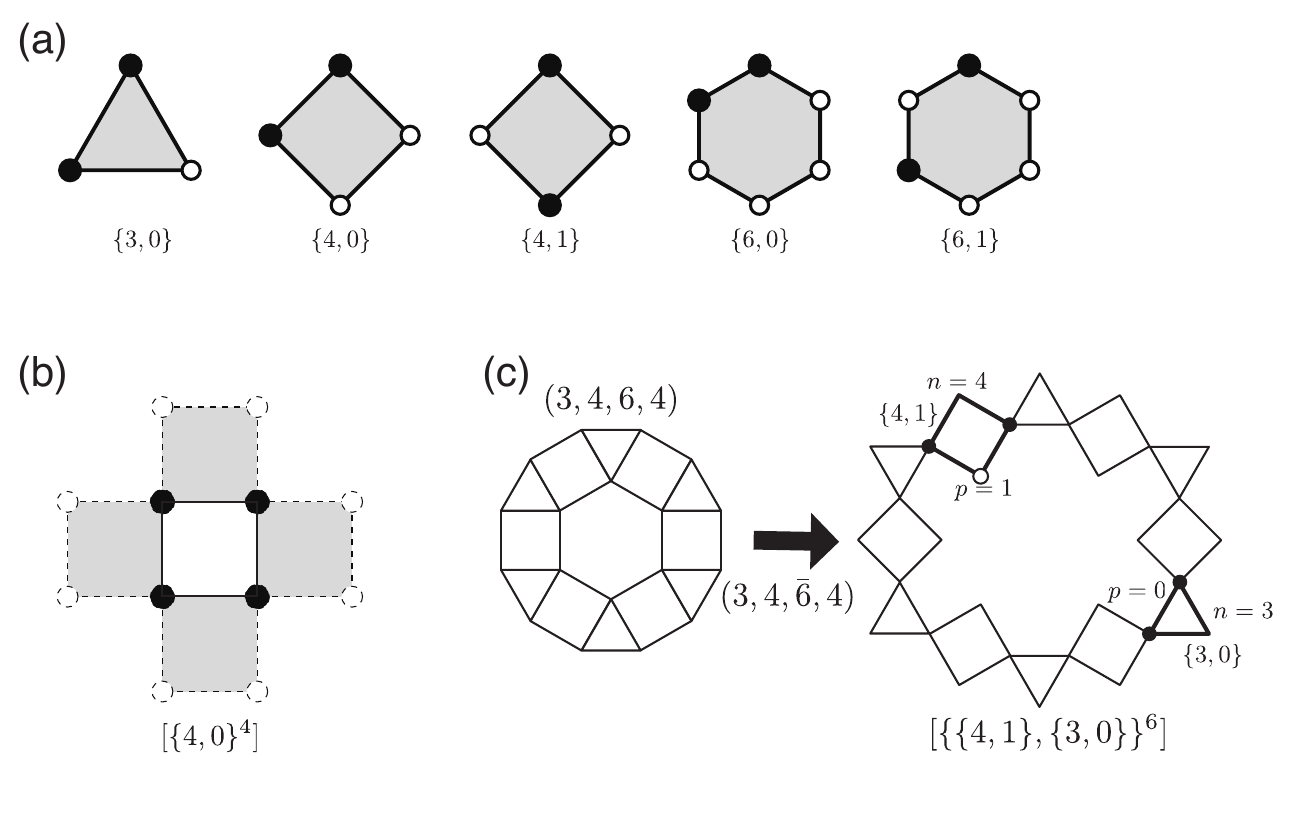}

  \caption{Link notation and worked examples.
    \textbf{(a)} Five representative link types $\{n,p\}$.
    Filled circles (\textbullet) mark the two joint vertices at which the link
    is hinged to its chain neighbours; open circles ($\circ$) mark the
    remaining $n-2$ vertices.  The index $p$ counts the isolated vertices on
    the boundary path between the two joints that faces the interior of the
    chain loop: $\{4,0\}$ has its joints at adjacent corners ($p=0$), whereas
    $\{4,1\}$ has them at opposite corners ($p=1$).
    \textbf{(b)} Simple chain $[\{4,0\}^4]$: four squares linked at adjacent
    joint vertices form a closed chain enclosing a square pore (solid outline);
    dashed lines indicate cut edges.
    \textbf{(c)} Worked example: the Type~C design of $(3,4,6,4)$.
    \emph{Left}: a patch of the parent tiling---one hexagon surrounded by
    six squares and six triangles.  The arrow carries the symbol
    $(3,4,{\bar 6},4)$, whose bar marks the hexagon family as removed;
    accordingly no hexagon appears in the right-hand drawing.
    \emph{Right}: the resulting kirigami chain $[\{\{4,1\},\{3,0\}\}^6]$,
    in which six squares ($\{4,1\}$: $n=4$ sides, $p=1$ isolated vertex per
    link) alternate with six triangles ($\{3,0\}$: $n=3$ sides, $p=0$ isolated
    vertices) around a 12-membered closed ring enclosing the pore.
    One link of each kind is drawn with a bold outline and annotated with its
    $n$ and $p$ values; circles have the same meaning as in~(a).}
  \label{fig:linknotation}
\end{figure}

We characterise each kirigami by the structure of its constituent chains.
A \emph{link} $\{n, p\}$ denotes a convex polygon with $n$ vertices,
participating in a chain through exactly two of its vertices, called
\emph{joint vertices}, at which it is hinged to its two chain neighbours.
Between these two consecutive joints, along the boundary path that lies
\emph{inside} the chain loop, $p$ \emph{isolated vertices} occur---boundary
vertices carrying no rigid connection.
The remaining $n - 2 - p$ vertices lie on the other boundary path (outside
the chain loop) and may serve as joints with tiles belonging to other chains
of the same unit cell, or as additional isolated vertices.
The parameter $p$ is distinct from the vertex coordination number $k$
used throughout the rest of the paper.
The value of $p$ plays two roles in the classification: for $k=5$ tilings
it is forced to satisfy the parity constraint (Section~\ref{sec:parity});
for $k=3$ tilings, $p\ge 1$ on selected links can break forced 3-cycles,
enabling Type~B designs without polygon removal.
For a chain composed of multiple link types, the notation uses nested braces
\[
  \bigl[\{\{n_1,p_1\}^{m_1},\, \{n_2,p_2\}^{m_2},\, \ldots\}^{m}\bigr],
\]
where the superscript denotes the number of times that part is repeated
(the largest $n_i$ is listed first, with the rest ordered clockwise).
Brackets denote a chain; multiple bracket groups separated by $\cdot$ indicate
a structure in which several geometrically distinct chain loops coexist within
the same unit cell.
Figure~\ref{fig:linknotation} illustrates representative link types and applies
the notation to the tiling $(3,4,{\bar 6},4)$ as a worked example.

\textbf{Example.}
Figure~\ref{fig:linknotation}(c) illustrates the complete construction for
the tiling $(3,4,{\bar 6},4)$, a Type~C design.
The hexagon family is removed; the remaining
six squares ($\{4,1\}$, each with one isolated vertex) and six triangles
($\{3,0\}$, no isolated vertex) are then released from their shared edges and
alternate to form the chain
$[\{\{4,1\},\{3,0\}\}^6]$---a 12-membered ring enclosing a central pore
where the hexagon used to be.
\subsection{Identified kirigami structures and design types}
\label{sec:designtypes}

\begin{figure}[htbp]
  \centering
  \includegraphics[width=0.85\textwidth]{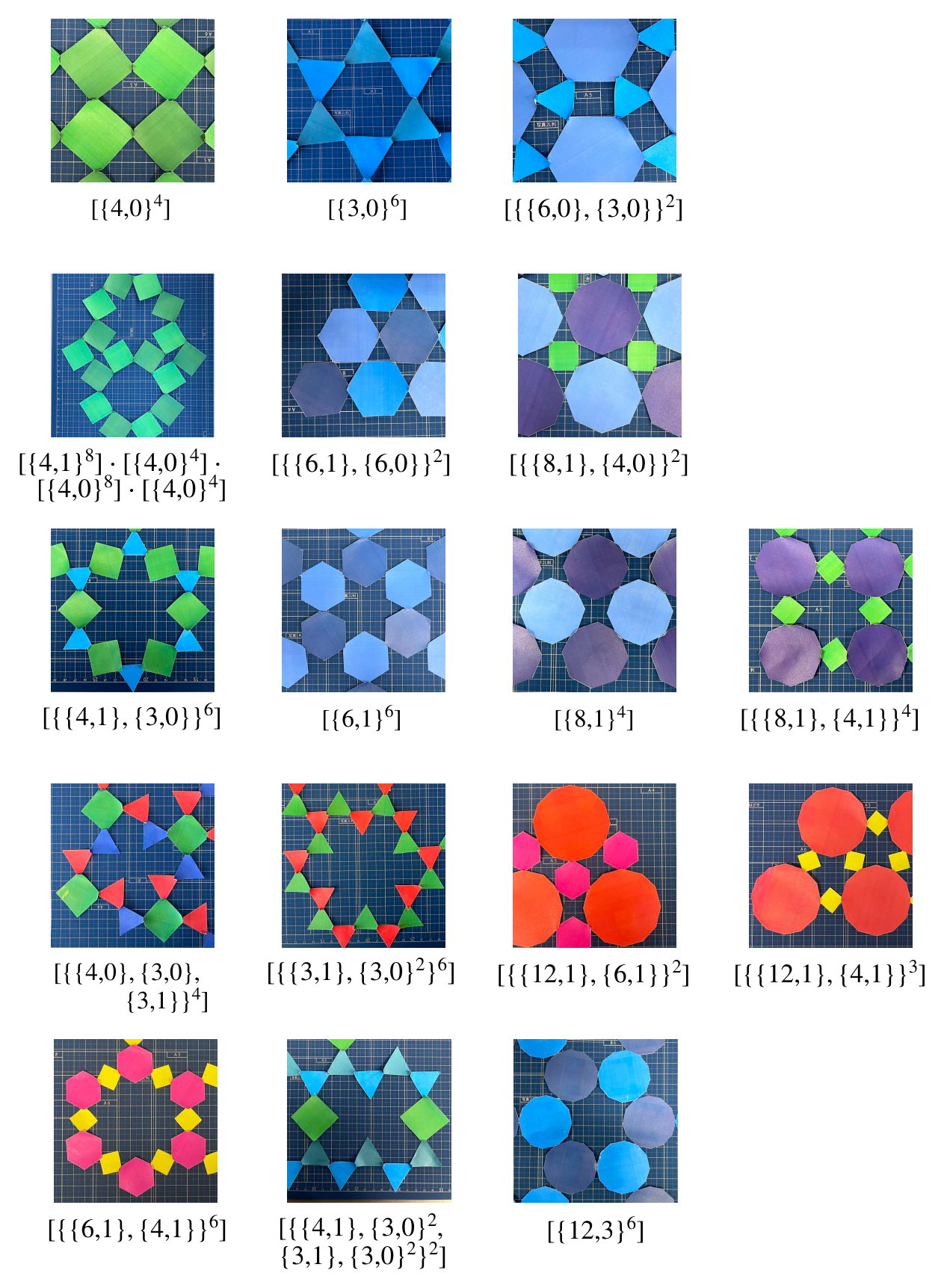}
  \caption{Physical kirigami models for the seventeen structures listed in
    Table~\ref{tab:kirigami}.  Each panel is labelled with the corresponding
    chain notation.  Models are fabricated from coloured card stock
    (12-sided polygons appear nearly circular at this scale) and
    photographed in the deployed state on a cutting mat.}
  \label{fig:practical}
\end{figure}

Table~\ref{tab:kirigami} lists the seventeen kirigami structures systematised in
this work, together with the parent tiling, design type, porosity~$\phi$,
and magnification factor~$M$; physical realisations of all seventeen
are shown in Figure~\ref{fig:practical}.
These physical realisations show that the deployment motions are achievable
with real thin-sheet materials.
The deployment paths, computed for every structure, are analysed in
Section~\ref{sec:paths} for the design for $(3,12,12)$ and the design of
largest magnification.

\medskip
\noindent\textit{Remark on structures with several parent tilings.}
Structures No.~1--3 and~5 of Table~\ref{tab:kirigami} have more than one parent:
the same rigid linkage is reached from different tilings by different
processes, so its metrics are given once.
The reason is systematic.  When a Type~A design is deployed to its maximum
extent, its pores may themselves become regular polygons, so that the deployed
state is again an Archimedean tiling; removing that polygon family from the
latter tiling then reproduces the same linkage with no cut at all, that is, as
a Type~D design.  Each of the three cut-only designs behaves this way:
$[\{3,0\}^6]$ from $(3,3,3,3,3,3)$ deploys into $(3,6,3,6)$ with the hexagons
as pores ($M=4.000$); $[\{\{6,0\},\{3,0\}\}^2]$ from $(3,6,3,6)$ deploys into
$(3,4,6,4)$ with the squares as pores ($M=1.866$); and $[\{4,0\}^4]$ from
$(4,4,4,4)$ deploys into $(4,4,4,4)$ itself, with alternating squares as pores
($M=2.000$).
Intermediate configurations can be Archimedean too, which accounts for the
remaining Type~D routes: $[\{4,0\}^4]$ passes through $(3,3,4,3,4)$ at
rotation angle $\theta=30^\circ$ (Section~\ref{sec:k5cases}), and
$[\{\{6,0\},\{3,0\}\}^2]$ passes through $(3,3,3,3,6)$, whose two
hexagon-independent triangles per unit cell touch the hexagons only at
vertices.
The Type~B design $[\{\{6,1\},\{6,0\}\}^2]$ from $(6,6,6)$ also deploys into an
Archimedean tiling: at its maximum ($M=4/3$) the hexagons are arranged as in
$(3,6,3,6)$, with the triangles as pores.  Here, however, removing the
triangles alone does not reproduce the linkage.  In $(3,6,3,6)$ every vertex
of a hexagon touches another hexagon, and the three hexagons around each
triangle would form a 3-cycle of links joined at vertices, which is rigid.
In the Type~B linkage one third of these contacts are isolated vertices
(the $p=1$ of $\{6,1\}$); they must be released after the removal, so that
this route, $({\bar 3},6,{\bar 3},6)$, is of Type~C.

\begin{table}[htbp]
\centering
\caption{Seventeen kirigami structures derived from Archimedean tilings.
A bar over a digit in the tiling symbol indicates the removed polygons
(Type~C and Type~D designs): a full polygon family, or---when the same
polygon type occurs several times at a vertex---the selected orbit within
that type, as in $({\bar 6},6,6)$ and $({\bar 3},{\bar 3},3,{\bar 3},6)$.
The selected orbit need not meet every vertex: in
$({\bar 3},12,{\overline{12}})$ the removed dodecagons (one of three colour
classes) meet two thirds of the vertices, and at the remaining vertices
both dodecagons are kept.  Structures No.~1--3 are obtained from three
parent tilings each, and No.~5 from two, by different design types; the
notation, $\phi$ and $M$ refer to the common linkage, with
$S_{\text{compact}}$ taken from the first parent listed.  Horizontal rules separate the structures of
Types~A and~D (No.~1--3), Type~B (No.~4--6; No.~5 also by Type~C) and
Type~C (No.~7--17).
Porosity $\phi = (S_{\text{deployed}}-S_{\text{material}})/S_{\text{deployed}}$
and magnification factor $M = S_{\text{deployed}}/S_{\text{compact}}$, where
$S_{\text{compact}}$ is the area of the unit cell of the parent tiling
(including removed polygons) and $S_{\text{deployed}}$ the maximal unit-cell
area reached by the deployment motion (Section~\ref{sec:paths}).}
\label{tab:kirigami}
\footnotesize
\setlength{\tabcolsep}{4pt}
\begin{tabular}{rlc>{\raggedright\arraybackslash}p{5.6cm}cc}
\toprule
No. & Parent tiling & Type & Kirigami notation & $\phi$ & $M$ \\
\midrule
\multirow{3}{*}{1} & $(4,4,4,4)$ & A
  & \multirow{3}{*}{$[\{4,0\}^4]$} & \multirow{3}{*}{0.500} & \multirow{3}{*}{2.000} \\
  & $({\bar 4},4,{\bar 4},4)$ & D & & & \\
  & $({\bar 3},{\bar 3},4,{\bar 3},4)$ & D & & & \\
\addlinespace
\multirow{3}{*}{2} & $(3,3,3,3,3,3)$ & A
  & \multirow{3}{*}{$[\{3,0\}^6]$} & \multirow{3}{*}{0.750} & \multirow{3}{*}{4.000} \\
  & $(3,{\bar 3},{\bar 3},3,{\bar 3},{\bar 3})$ & D & & & \\
  & $(3,{\bar 6},3,{\bar 6})$ & D & & & \\
\addlinespace
\multirow{3}{*}{3} & $(3,6,3,6)$ & A
  & \multirow{3}{*}{$[\{\{6,0\},\{3,0\}\}^2]$} & \multirow{3}{*}{0.464} & \multirow{3}{*}{1.866} \\
  & $(3,{\bar 4},6,{\bar 4})$ & D & & & \\
  & $({\bar 3},{\bar 3},3,{\bar 3},6)$ & D & & & \\
\midrule
4 & $(4,4,4,4)$ & B
  & $[\{4,1\}^8]\cdot[\{4,0\}^4]\cdot[\{4,0\}^8]\cdot[\{4,0\}^4]$ & 0.600 & 2.500 \\
\addlinespace
\multirow{2}{*}{5} & $(6,6,6)$ & B
  & \multirow{2}{*}{$[\{\{6,1\},\{6,0\}\}^2]$} & \multirow{2}{*}{0.250} & \multirow{2}{*}{1.333} \\
  & $({\bar 3},6,{\bar 3},6)$ & C & & & \\
\addlinespace
6 & $(4,8,8)$ & B
  & $[\{\{8,1\},\{4,0\}\}^2]$ & 0.281 & 1.391 \\
\midrule
7 & $(3,4,{\bar 6},4)$ & C
  & $[\{\{4,1\},\{3,0\}\}^6]$ & 0.775 & 2.652 \\
8 & $({\bar 6},6,6)$ & C
  & $[\{6,1\}^6]$ & 0.500 & 1.333 \\
9 & $({\bar 4},8,8)$ & C
  & $[\{8,1\}^4]$ & 0.293 & 1.172 \\
10 & $(4,{\bar 8},8)$ & C
  & $[\{\{8,1\},\{4,1\}\}^4]$ & 0.579 & 1.391 \\
11 & $(3,3,{\bar 4},3,4)$ & C
  & $[\{\{4,0\},\{3,0\},\{3,1\}\}^4]$ & 0.766 & 3.123 \\
12 & $(3,3,3,3,{\bar 6})$ & C
  & $[\{\{3,1\},\{3,0\}^2\}^6]$ & 0.866 & 4.265 \\
13 & $({\bar 4},6,12)$ & C
  & $[\{\{12,1\},\{6,1\}\}^2]$ & 0.266 & 1.152 \\
14 & $(4,{\bar 6},12)$ & C
  & $[\{\{12,1\},\{4,1\}\}^3]$ & 0.412 & 1.244 \\
15 & $(4,6,{\bar{12}})$ & C
  & $[\{\{6,1\},\{4,1\}\}^6]$ & 0.729 & 1.562 \\
16 & $(3,3,3,{\bar 4},4)$ & C
  & $[\{\{4,1\},\{3,0\}^2,\{3,1\},\{3,0\}^2\}^2]$ & 0.790 & 3.478 \\
17 & $({\bar 3},12,{\overline{12}})$ & C
  & $[\{12,3\}^6]$ & 0.423 & 1.072 \\
\end{tabular}
\end{table}

\begin{figure}[htbp]
  \centering
  \includegraphics[width=\textwidth]{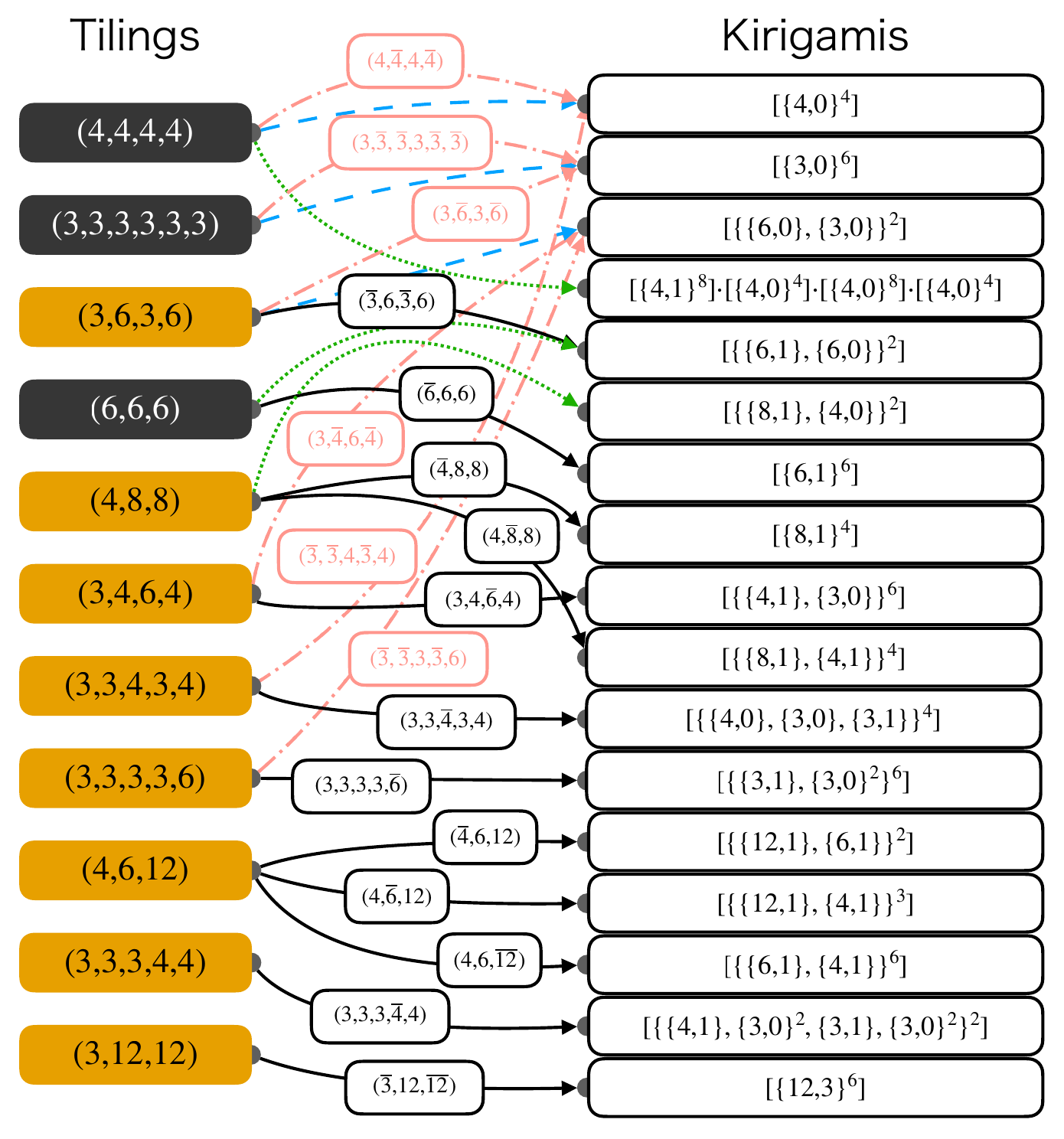}
  \caption{Mapping from Archimedean tilings (left column) to kirigami structures
    (right column).  The background shading of the left-hand boxes distinguishes
    the three regular (Platonic) tilings $(4,4,4,4)$, $(3,3,3,3,3,3)$ and
    $(6,6,6)$ (dark) from the eight semi-regular tilings (orange); it carries
    no deployability information.
    Arrow styles encode the design type: blue dashed = Type~A,
    green dotted = Type~B, black solid = Type~C, pink dash-dotted = Type~D.
    The boxes placed on the Type~C and Type~D arrows give the modified tiling
    symbol, in which a bar over a digit marks the removed polygons (a whole family or one
    orbit of it; see Table~\ref{tab:kirigami}).}
  \label{fig:diagram}
\end{figure}

Figure~\ref{fig:diagram} provides a visual overview of the complete mapping
from all parent tilings to kirigami structures, with arrows colour-coded by
design type (blue dashed = Type~A, green dotted = Type~B, black solid =
Type~C, pink dash-dotted = Type~D).

The design processes fall into four types based on the relation between the
parent tiling and the resulting kirigami notation.  The present theory gives
each type a precise geometric meaning:

\begin{description}
  \item[Type A (blue dashed arrow):] All polygons are used as links and no polygon
    family is removed; edge cuts are applied so that every tile is hinged
    at each of its vertices, i.e.\ there is no isolated vertex and every
    link is of the form $\{n,0\}$.  The linkage is then a fully hinged
    linkage (one hinge on every shared edge), which exists only for even
    $k$ (Corollary~\ref{cor:typeA}).
    Type~A is realised for the $k=4$ tilings $(4,4,4,4)$ and $(3,6,3,6)$
    and for the $k=6$ tiling $(3,3,3,3,3,3)$, and is excluded for $k=3$
    and $k=5$.

  \item[Type B (green dotted arrow):] All polygons are used as links and no polygon
    family is removed, as in Type~A, but the cut pattern leaves isolated
    vertices: some tiles are unhinged at some of their vertices, so that
    links with $p\ge1$ occur.  Types~A and~B are thus distinguished at the
    level of a single vertex, by whether the joints there form a perfect
    matching of the tiles around it (Lemma~\ref{lem:parity}).
    Every cut-only design for odd $k$ is of Type~B.
    The linkage remains connected: each tile is hinged at three or more of
    its vertices and belongs to several chain loops, which may differ in
    kind.  When they do, the compound notation $[\cdots]\cdot[\cdots]\cdot\ldots$
    lists them in turn; when they are mutually congruent, a single bracket
    suffices.
    For the $k=4$ tiling $(4,4,4,4)$, isolated vertices yield chain loops
    of three kinds.
    For the $k=3$ tilings $(6,6,6)$ and $(4,8,8)$, isolated vertices ($p=1$)
    at alternating hexagons and at the octagon--octagon contacts,
    respectively, break the forced 3-cycles
    (Table~\ref{tab:kirigami}).

  \item[Type C (black solid arrow):] A polygon family---or, when the parent
    tiling carries several tiles of the same type at each vertex, a selected
    orbit within one type (e.g.\ one of the three hexagon positions in
    $(6,6,6)$, giving $({\bar 6},6,6)$)---is removed from the
    tiling, and edge cuts are then applied to the tiles that remain.
    Removal opens the closed cycle of tiles surrounding each affected vertex
    into a path, lowering the effective coordination number: for $k=3$
    tilings this eliminates the forced 3-cycles, and for $k=5$ tilings it
    lifts the odd-parity constraint, a path admitting a consistent
    assignment of hinges and isolated vertices whatever its length.
    The number of removed polygon classes is not restricted: the removed
    set need only be periodic and leave the remaining tiles connected.
    Among the $k=3$ tilings it is realised for all four, and is the only
    type obtained for $(4,6,12)$ and $(3,12,12)$; for $(3,12,12)$ two
    removals are needed, the triangle family and one of three dodecagon
    orbits, because removing the triangles alone leaves the 3-cycles of
    dodecagons around each triangle site.  Among the
    $k=5$ tilings it is the only type realised for $(3,3,3,4,4)$.
    It is also available, though not required, for the $k=4$ tiling
    $(3,4,6,4)$ via $(3,4,{\bar 6},4)$: the squares and triangles left by the
    hexagon removal still share edges, so cuts are needed and the design is
    of Type~C rather than Type~D.
    A second $k=4$ instance is $({\bar 3},6,{\bar 3},6)$: removing the
    triangles of $(3,6,3,6)$ leaves hexagons that meet only at vertices, but
    the three hexagons around each removed triangle are pairwise joined and
    so form a 3-cycle of links; releasing one third of these vertex contacts
    is a cut, and gives structure No.~5.  Removal can thus also create
    3-cycles among tiles joined only at vertices, which further cuts must
    open.

  \item[Type D (pink dash-dotted arrow):] Polygon removal only; no edge cuts
    are made.
    A selected subset of polygons---either a full polygon family
    (e.g.\ all hexagons in $(3,6,3,6)$, all squares in $(3,4,6,4)$,
    all triangles in $(3,3,4,3,4)$) or a
    specific orbit within a single polygon type (e.g.\ alternating squares
    in $(4,4,4,4)$, alternating triangles in $(3,3,3,3,3,3)$, three of
    four triangle positions in $(3,3,3,3,6)$)---is removed such that the
    remaining tiles connect only at vertices, creating a naturally
    deployable structure.
    The precise removal pattern is encoded by the bar notation in the
    parent tiling symbol (Table~\ref{tab:kirigami}).
    Closing the pores (re-inserting the removed polygons) recovers
    the parent Archimedean tiling in its compact state.
    Available for $k=4$ tilings ($(4,4,4,4)$, $(3,6,3,6)$, and $(3,4,6,4)$),
    the $k=5$ tilings $(3,3,3,3,6)$ and $(3,3,4,3,4)$,
    and the $k=6$ tiling $(3,3,3,3,3,3)$.
\end{description}

The $k$-value of the parent tiling constrains the available design types:
\[
  \begin{aligned}
    k=3 &\;\mapsto\; \text{Types B, C}, &\qquad
    k=4 &\;\mapsto\; \text{Types A, B, (C), D}, \\
    k=5 &\;\mapsto\; \text{Types (B), C, D}, &\qquad
    k=6 &\;\mapsto\; \text{Types A, D}.
  \end{aligned}
\]
(For $k=3$, Type~B via isolated vertices is available for $(6,6,6)$ and
$(4,8,8)$, and Type~C for all four tilings, including $(3,12,12)$
(Section~\ref{sec:paths}); Type~A is excluded for $k=3$ and $k=5$ by
Corollary~\ref{cor:typeA}.
For $k=4$, Type~D requires alternating polygon removal and is available for
$(4,4,4,4)$, $(3,6,3,6)$, and $(3,4,6,4)$;
Type~C is parenthesised because it is never \emph{required} at $k=4$---cuts
alone already suffice---but it is nonetheless realisable, the instances
in Table~\ref{tab:kirigami} being $(3,4,{\bar 6},4)$ and
$({\bar 3},6,{\bar 3},6)$.
For $k=5$, Type~D is available for $(3,3,3,3,6)$, via removal of
selected triangle sub-families, and for $(3,3,4,3,4)$, via removal of the
entire triangle family;
Type~B is parenthesised because it is theoretical only: the
odd-parity lemma does not exclude it for any of the three tilings, but no
structure has been realised (Conjecture~\ref{conj:consecutive} and
Section~\ref{sec:k5cases}).)
The vertex coordination number thus constrains which design types are
available for each parent tiling and explains why isolated vertices or
polygon removal are required for $k=3$ and $k=5$; it does not by itself
determine which of the admissible designs are realised.

\subsection{Deployment paths, reference states and metrics}
\label{sec:paths}

Definition~\ref{def:deployable} requires a continuous path from the compact
to the deployed state.  We make both end states precise and compute the
path for every design; it is presented here for two: the design for
$(3,12,12)$, and the design of largest magnification, No.~12 of Table~\ref{tab:kirigami}.

\medskip
\noindent\textit{Reference states.}
The \emph{compact state} is the parent tiling itself, with every remaining
link in its original position.  Its area $S_{\text{compact}}$ is the area of
a unit cell of the parent tiling, including the area of any removed
polygons; a Type~C or Type~D design therefore already has $\phi>0$ in the
compact state.
A deployment path is a continuous family of configurations, starting from
the compact state, along which each link moves as a rigid body, every hinge
constraint holds, and no two links overlap; the unit cell may change its
size and shape along the path.
The \emph{deployed state} is the configuration of maximal unit-cell area
reached along such paths, and the porosity~$\phi$ and magnification
factor~$M$ in Table~\ref{tab:kirigami} are evaluated there.
This definition removes the dependence on how far a physical model happens
to be opened.

\medskip
\noindent\textit{Numerical method.}
We model each design as a periodic linkage.  The unknowns are the position
and orientation of every link in a unit cell together with the two lattice
vectors, and each hinge contributes two equations; one link is anchored and
the direction of one lattice vector is fixed, which removes the rigid
motions of the plane.  For both designs below, the dimension of the
solution set at the compact state equals $\DOF+1$, the index
of~\eqref{eq:maxwellcell} with the lattice vectors free.  Starting from the compact state, the path is traced
by small steps along the projection of the gradient of the unit-cell area
onto the tangent space of the constraint set, each step being followed by
a Newton correction that restores the hinge equations to machine
precision.  At every step two inequality conditions are enforced: links
that are not hinged to each other must not overlap (separating-axis test
for convex polygons), and two hinged links must not rotate through each
other about their common hinge.  The path ends when the area gradient
vanishes on the constraint set; for designs with several internal
degrees of freedom the computation is repeated from randomly perturbed
initial directions, and the largest area reached is retained.
The same computation gives the deployment path and the deployed state, and
hence $\phi$ and $M$, of every
structure in Table~\ref{tab:kirigami}; for the Type~B structures No.~4--6
the hinge layouts are those of the physical models.  For the two designs
below, the path is followed in detail.
The code is provided with this article (Data accessibility).

\begin{figure}[htbp]
  \centering
  \includegraphics[width=\textwidth]{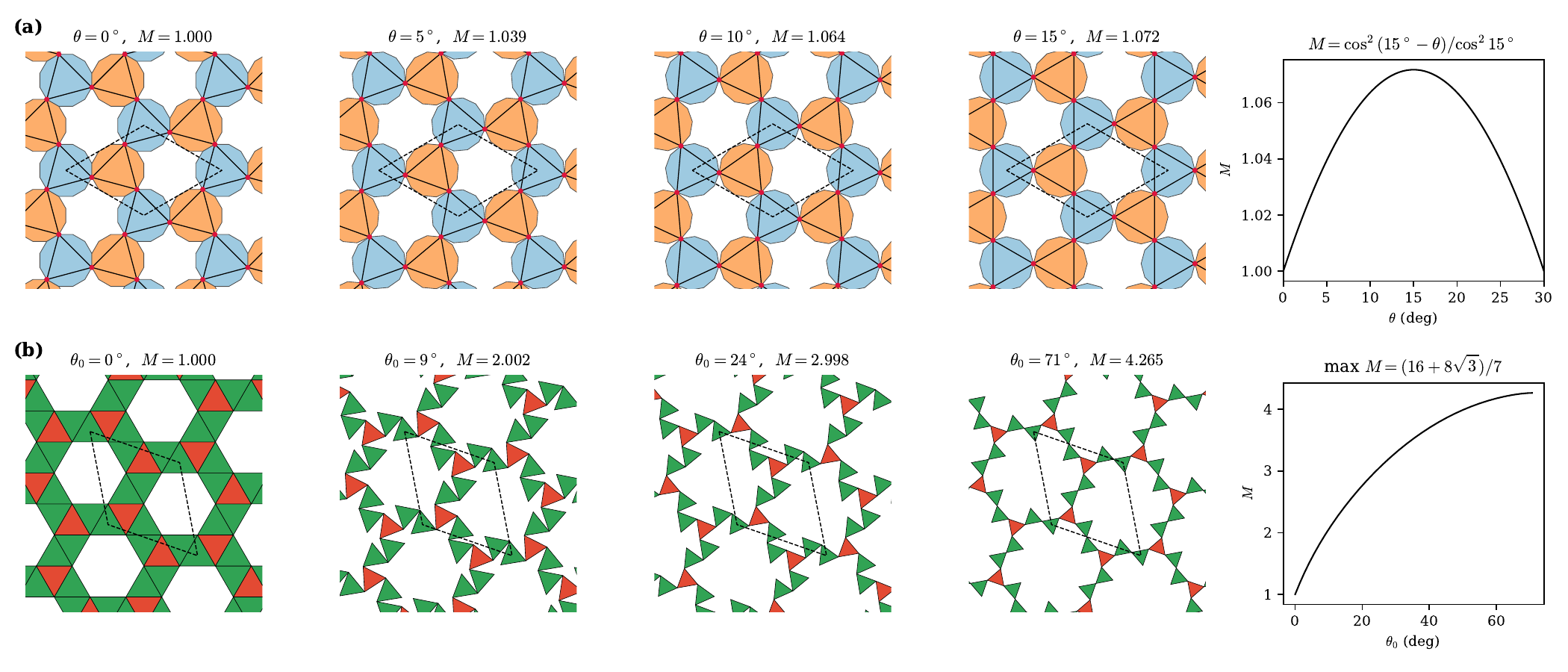}
  \caption{Computed deployment paths.  The dashed parallelogram is the
    periodic unit cell.
    \textbf{(a)} $(3,12,12)$ via $({\bar 3},12,{\overline{12}})$, chain
    $[\{12,3\}^6]$.  Red dots are the hinges; each dodecagon acts as the
    rigid triangle spanned by its three hinges (black), so that the linkage
    is a kagome linkage.  Neighbouring dodecagons (blue, orange) rotate by
    $\pm\theta$; the right panel gives $M(\theta)$.
    \textbf{(b)} $(3,3,3,3,6)$ via $(3,3,3,3,{\bar 6})$, chain
    $[\{\{3,1\},\{3,0\}^2\}^6]$, along the path that keeps the
    threefold symmetry about the hexagon centres; the triangles carrying three
    hinges are shown in red, and $\theta_0$ is the rotation of one of them.
    The right panel gives $M$ along the path.
    Animations of both paths are provided as electronic supplementary
    material (movies~1 and~2).}
  \label{fig:paths}
\end{figure}

\medskip
\noindent\textit{$(3,12,12)$: a kagome linkage of dodecagons.}
In $(3,12,12)$ the three dodecagons around each triangle are pairwise
edge-adjacent (the 3-cycles of Case~(ii) in the proof of
Theorem~\ref{thm:kvalue}), so removing the triangle family alone does not
open all 3-cycles.  Colouring the dodecagons in three classes so that
edge-adjacent dodecagons receive different colours, we remove in addition
one colour class.  The remaining dodecagons form a honeycomb arrangement in
which each shares an edge with three others; cutting these edges and
keeping a hinge at one end of each gives the chain $[\{12,3\}^6]$, six
dodecagons around the site of each removed one.
Each dodecagon is hinged at three vertices, every fourth vertex of its
boundary, and acts as the rigid equilateral triangle spanned by them; the
structure is therefore a kagome linkage, with $N=2$ links and $H=3$
hinges per unit cell and index $\DOF=0$, like the $k=6$ linkage
$[\{3,0\}^6]$ (Section~\ref{sec:mainresult}).
Of the $2^3=8$ ways of choosing the hinged end of the three shared edges
per unit cell, only the two mirror-image choices with threefold symmetry
(on each dodecagon, all three hinges are at the same end of the shared edge
with respect to the sense of rotation) deploy; the other six do not move.
Along the path the two dodecagons of the unit cell rotate by $\pm\theta$,
the unit cell remains hexagonal with lattice constant
$\sqrt3\,\cos(15^\circ-\theta)/\sin 15^\circ$, and
\begin{equation}
  M(\theta)=\frac{\cos^2(15^\circ-\theta)}{\cos^2 15^\circ},
  \label{eq:M31212}
\end{equation}
which reaches its maximum $M=1/\cos^2 15^\circ\approx1.072$
($\phi=0.423$, compared with $\phi=0.381$ in the compact state) at
$\theta=15^\circ$, where the hinge triangles form the untwisted kagome
configuration (Figure~\ref{fig:paths}(a)).  At $\theta=30^\circ$ the
structure returns to the compact state in mirror image.  Links that are
not hinged to each other remain at least $2.7$ edge lengths apart along
the whole path, and hinged links touch only at their hinge.
The mechanism is the same as that of $[\{6,1\}^6]$ from $({\bar 6},6,6)$,
whose maximum is $1/\cos^2 30^\circ=4/3$, and the rotating octagons
$[\{8,1\}^4]$ from $({\bar 4},8,8)$ reach $1/\cos^2 22.5^\circ\approx1.172$
(Table~\ref{tab:kirigami}): in all three cases $M_{\max}=1/\cos^2(\pi/n)$
for $n$-gonal links, so the expansion becomes small for large~$n$.

\medskip
\noindent\textit{$(3,3,3,3,{\bar 6})$: the design of largest magnification.}
Removing the hexagons leaves eight triangles per unit cell joined along nine
shared edges, all of which are cut and hinged; triangles carrying three
hinges are linked in a honeycomb pattern by pairs of triangles carrying
two.  The index is $\DOF=3\cdot8-2\cdot9=6$, and of the ten periodic
hinge assignments four deploy from the compact state without overlap.
Figure~\ref{fig:paths}(b) follows the path that preserves the threefold
symmetry about the hexagon centres, a one-parameter family.  The unit cell
remains hexagonal, its lattice constant growing from $\sqrt7$ to
$2(1+\sqrt3)$, and $M$ increases monotonically to
\begin{equation}
  M_{\max}=\frac{(2+2\sqrt3)^2}{7}=\frac{16+8\sqrt3}{7}\approx4.265,
  \qquad \phi=0.866,
\end{equation}
attained when each pair of two-hinged triangles between neighbouring
three-hinged triangles is fully stretched (right-most configuration in
Figure~\ref{fig:paths}(b)).  The smallest gap between links
that are not hinged to each other grows monotonically from zero to one
edge length.  Unconstrained ascent from randomly perturbed initial
directions, using all six internal degrees of freedom, reaches the same
maximal area, so the symmetric state is the deployed state.
Animations of both paths are provided as electronic supplementary
material (movies~1 and~2).

\section{Discussion}
\label{sec:discussion}

\subsection{Unifying role of the vertex coordination number}

The $k$-value theorem (Section~\ref{sec:mainresult}) ties the 3-cycle
condition to a single combinatorial invariant of the tiling, and the same
invariant fixes the Maxwell index of the fully hinged
linkage,~\eqref{eq:maxwellfull}, and, through the odd-parity lemma, whether
that linkage exists at all.
This is possible because, for uniform tilings, the local geometry at every vertex
is identical: these properties are all determined by the same cyclic
arrangement of $k$ tiles.

The result is not confined to the Archimedean tilings.
By Corollary~\ref{cor:regular}, in any edge-to-edge tiling by regular
polygons---including $k$-uniform tilings, whose vertices need not all
have the same $k$---3-cycles occur only at vertices with $k=3$ or around
triangles whose vertices all have $k=3$.
For tilings by general convex polygons, Case~(i) of the proof still
applies, but Case~(ii) relies on the bound $\alpha\ge\pi/3$ for regular
polygons, and we have not established the statement in that setting.
The upper bound~\eqref{eq:anglesum-upper} uses only the convexity of the
tiles; the lower bound $\beta_{ij}\ge\pi/3$ is the only step that fails.
Hence the argument carries over unchanged to edge-to-edge tilings by convex
polygons whose interior angles are all at least $\pi/3$: a 3-cycle again
forces a vertex with $k=3$, although the enclosed region need not be a
single tile.  Going beyond this requires another way to bound the
angles~$\beta_{ij}$ from below.
Within the Archimedean family, the theorem treats in a unified framework the well-known square
lattice ($k=4$, deployable) together with the honeycomb ($k=3$,
non-deployable via edge cuts alone without isolated vertices) and the
triangular lattice ($k=6$, fully hinged linkage with zero index).

\subsection{Comparison with existing frameworks}

The wallpaper-group classification of \citet{Liu2021} characterises deployability
through symmetry operations of the cut pattern rather than the parent tiling.
Our approach is complementary: the $k$-value is a property of the tiling alone
and determines which design types are geometrically available, while the
wallpaper-group framework then specifies which symmetry classes the resulting
kirigami can belong to.

The Hamiltonian-cycle method of \citet{Liu2022} for quasicrystalline tilings also
avoids 3-cycles by construction, consistent with our theorem: a Hamiltonian
cycle through the tile-adjacency graph visits each tile exactly once and cannot
include a 3-cycle sub-path unless forced by vertex geometry.
Their tile removal method, which takes out a tile from each 3-cycle, is
closest to our polygon removal.  The present classification systematises
this idea for the Archimedean tilings: the $k$-value theorem and the
odd-parity lemma identify when isolated vertices or removal are required
($k=3$ and $k=5$), removal of a single orbit within one polygon type (as in
$({\bar 6},6,6)$) extends the choice beyond whole tile types, and the
distinction between Types~C and~D records whether further cuts are needed
after removal.
The additive design framework of \citet{Dudte2023} models cut negative space as
four-bar linkages, implicitly assuming $k=4$ geometry; our theorem clarifies
the topological reason why this works for square-lattice kirigami and how it
generalises to $k=4$ Archimedean tilings such as $(3,6,3,6)$ and $(3,4,6,4)$.

\subsection{Generality of the parity constraint for $k=5$ tilings}
\label{sec:parity-general}

The odd-parity lemma (Section~\ref{sec:parity}) and the case study
(Section~\ref{sec:k5cases}) were presented for the three Archimedean tilings
with $k=5$.  We now examine how far these results extend to arbitrary uniform
planar tilings with $k=5$.

\paragraph{Universality of the parity lemma.}
The lemma relies only on the fact that a maximum matching on the cycle $C_k$
leaves $k - 2\lfloor k/2\rfloor$ vertices unmatched.  This is a purely
combinatorial property of the cycle graph and holds for \emph{any} uniform
planar tiling with odd $k$, Archimedean or otherwise.

\paragraph{Type~B feasibility as a colouring problem.}
For a Type~B design to be globally realisable, the choices of inactive
tile made at different vertices must be mutually consistent with the
lattice periodicity.
We expect this requirement to reduce to a colouring problem---for
instance, a proper 2-colouring---on a \emph{constraint graph}
$\mathcal{G}$, whose nodes are the vertices of the parent tiling and whose
edges connect pairs of vertices that share the same candidate inactive
tile; we have not established such a reduction.
In these terms, Conjecture~\ref{conj:consecutive} asserts that, for the three Archimedean tilings
with $k=5$, non-consecutive even-edged polygons correspond to a
2-colourable constraint graph and consecutive ones to a graph that is not
2-colourable; neither direction has been proven.

\paragraph{Extension to non-Archimedean $k=5$ tilings.}
For a general (non-Archimedean) uniform tiling with $k=5$, the polygon types
may vary in a richer way.  The parity lemma
remains in force, but any colouring criterion requires explicit
construction of $\mathcal{G}$ for each tiling.
A complete characterisation of which $k=5$ uniform tilings admit Type~B
designs---expressed as a simple local condition analogous to the
consecutive/non-consecutive criterion---remains an open problem.

\subsection{Design guidelines}

The classification suggests the following practical guidelines:
\begin{enumerate}
  \item \textbf{Select parent tiling by $k$:}  For a deployable kirigami without
    polygon removal, $k=4$ tilings are the natural choice; $k=5$ tilings
    are admissible in principle, but no cut-only $k=5$ design has yet been
    realised.
    The $k=4$ tilings $(4,4,4,4)$, $(3,6,3,6)$, and $(3,4,6,4)$ offer
    deployability with the fewest required cuts.
    Additionally, $(6,6,6)$ and $(4,8,8)$ ($k=3$) admit Type~B structures
    via isolated vertices without polygon removal, and the $k=6$
    tiling $(3,3,3,3,3,3)$ admits Type~A via direct edge cuts.

  \item \textbf{$k=5$ tilings:} The three $k=5$ tilings require isolated
    vertices or polygon removal at every vertex (odd-parity lemma) and offer
    richer geometric variety than $k=4$ designs.
    Among them, $(3,3,3,3,6)$ and $(3,3,4,3,4)$ additionally admit Type~D
    designs without further cuts, via removal of selected triangle
    sub-families and of the entire triangle family, respectively.

  \item \textbf{$k=3$ tilings via polygon removal:} All four $k=3$
    tilings can be made deployable by removing
    a polygon family---or one orbit within a single polygon type, as in
    $({\bar 6},6,6)$---so that the cycle of tiles at each vertex opens into
    a path (Type~C), trading structural density for deployability;
    $(3,12,12)$ needs both, $({\bar 3},12,{\overline{12}})$, and expands
    only slightly ($M=1.072$).
    The tilings $(6,6,6)$ and $(4,8,8)$ additionally admit Type~B structures
    via isolated vertices, without polygon removal.

  \item \textbf{$k=6$ tiling:} The fully hinged linkage of the triangular
    lattice $(3,3,3,3,3,3)$ has zero index (a Maxwell lattice) and
    nevertheless deploys
    (Type~A); alternating polygon removal without cuts gives the same
    linkage (Type~D).
\end{enumerate}

\medskip
\noindent\textit{Remark on porosity and magnification factor.}
Two quantitative metrics characterise each deployed structure:
the porosity $\phi = (S_{\text{deployed}}-S_{\text{material}})/S_{\text{deployed}}$
(fraction of open area) and the magnification factor
$M = S_{\text{deployed}}/S_{\text{compact}}$ (ratio of deployed to compact area).
These depend on the specific cut pattern and polygon edge-length ratios, not
on the design type or chain notation alone.
Both are evaluated at the maximal-area configuration relative to the parent
tiling (Section~\ref{sec:paths}), and the values for all seventeen structures
are listed in Table~\ref{tab:kirigami}.
Optimising $M$ for a prescribed target shape is a non-trivial inverse
problem, analogous to \citet{Choi2019}, and is also left for future work
(Section~\ref{sec:limitations}).

The computed values nonetheless reveal a clear trend that informs
structure selection.
Among all seventeen structures, the Type~C design from the $k=5$ tiling
$(3,3,3,3,6)$ via $(3,3,3,3,{\bar 6})$---chain
$[\{\{3,1\},\{3,0\}^2\}^6]$---simultaneously achieves the highest
magnification ($M = 4.265$) and the highest porosity ($\phi = 0.866$).
It is therefore the natural first choice when maximum area expansion
(e.g.\ deployable antennas, solar panels, or flat-pack packaging) or
maximum open-area fraction (e.g.\ filtration or ventilation membranes)
is the primary objective.
This simultaneous optimality reflects two structural advantages.
First, the triangular tiles of this $k=5$ tiling have a smaller area
per unit edge length than squares or hexagons, so the same amount of
material spans a larger deployed footprint.
Second, the hexagon removal creates large open pores in the deployed
state, while the dense triangle chain still folds compactly, yielding
both a large $M$ and a high $\phi$.
The Type~A design from the $k=6$ tiling $(3,3,3,3,3,3)$ offers the
second-highest magnification ($M = 4.000$).
By contrast, the Type~C structures derived from $k=3$ tilings occupy a low
and narrow band ($M = 1.07$--$1.56$), reflecting the area sacrificed to
polygon removal in tilings whose links are large octagons, dodecagons or
hexagons; those derived from $k=5$ tilings, built from triangles and squares,
lie much higher ($M = 3.12$--$4.27$).
When a moderate and predictable expansion ratio is preferred, the
$k=4$ designs provide a narrow, well-bounded range
($M = 1.87$--$2.50$) without polygon removal.

\subsection{Limitations and future work}
\label{sec:limitations}

The present analysis is purely geometric and does not account for elastic
deformation of the polygon bodies, finite-thickness effects, or the
mechanical properties of real thin-sheet materials;
extending the $k$-value criterion to non-uniform (decorated or distorted)
tilings and to three-dimensional kirigami remains an open problem.
The naming rule introduced in Section~\ref{sec:results} provides a systematic
language for chain structures, and a more general algebraic characterisation
(e.g.\ in terms of the fundamental group of the deployed pore pattern) would
further unify the theory.

Three theoretical gaps remain within the present framework.
First, as noted in Section~\ref{sec:k5cases}, the availability of
Type~B design for the $k=5$ tilings is undecided: none has been realised,
and none has been excluded, including for $(3,3,3,4,4)$; the
consecutive/non-consecutive criterion is a conjecture, which could be
settled by deciding the 2-colourability of the constraint graph
$\mathcal{G}$ (Section~\ref{sec:parity-general}).
Second, as noted in Section~\ref{sec:maxwell}, Maxwell counting does not
decide the deployability of periodic linkages; a constructive proof
showing that the cut patterns listed in
Table~\ref{tab:kirigami} admit a continuous rigid-body deployment motion
remains to be established in general; the computed paths of
Section~\ref{sec:paths} settle two cases, and the physical models in
Figure~\ref{fig:practical} serve as empirical evidence for the others.
The question of which cut patterns maximise $M$ or achieve
prescribed shapes---a natural analogue of the inverse-design problem of
\citet{Choi2019}---is left for future work.
Third, the $k$-value theorem establishes which design types are admissible
for each tiling but provides only a necessary condition for the existence of
a valid cut pattern; it does not guarantee that such a pattern exists for
every admissible type, nor that the seventeen structures in
Table~\ref{tab:kirigami} constitute an exhaustive enumeration.
Apart from the exclusions recorded in Table~\ref{tab:classification},
additional structures may exist for any Archimedean tiling: the $k$-value
theorem cannot exclude them on theoretical grounds alone.
For $(3,12,12)$ the only structure found requires removing two polygon
classes (Section~\ref{sec:paths}); whether isolated vertices alone can
make it deployable (Type~B) remains open.
The structures in Table~\ref{tab:kirigami} repeat with the unit cell of the
parent tiling or a small multiple of it.
Hinge layouts with longer periods can yield further deployable structures
from the same parent tiling, sometimes with larger magnification; their
systematic enumeration is left for future work.
Longer periods also allow cells with and without polygon removal to be
combined.  For example, removing one square in every $2\times2$ block of
$(4,4,4,4)$ and keeping a hinge at one end of every remaining shared edge
gives a Type~C design with respect to the $2\times2$ supercell: the
remaining squares follow the rotating-square motion of $[\{4,0\}^4]$, and
the method of Section~\ref{sec:paths} gives $M=2.000$ and $\phi=0.625$ at
maximal area, without overlap along the path.  Such combinations do not
escape the constraints of Section~\ref{sec:theory}, which act at every
vertex whichever cell it belongs to, and whether the motions of
neighbouring cells are compatible has to be checked in each case.
A complete enumeration of all valid cut patterns for each Archimedean tiling
remains an open problem requiring constructive or physical-model methods
beyond the present theoretical framework.

\section*{Data accessibility}

All data supporting this study are included in the article and its
electronic supplementary material.
The Python code used in this study is available at
\url{https://github.com/takashi-randomwalker/archimedean-kirigami}
(MIT licence) and archived at Zenodo (doi:\,\href{https://doi.org/10.5281/zenodo.25517896}{\nolinkurl{10.5281/zenodo.25517896}}):
it enumerates the 3-cycles of the tile-adjacency graphs of the
eleven Archimedean tilings (Section~\ref{sec:mainresult}), and it computes
the deployment paths and the maximal-area configurations from which the
porosity $\phi$ and magnification factor $M$ in Table~\ref{tab:kirigami}
are obtained (Section~\ref{sec:paths}).

\section*{Declaration of AI use}

The authors used Claude (Anthropic), a large language model, to assist with
language editing, consistency checking and LaTeX preparation, and to assist in
examining and revising the theoretical arguments, including the proof of the
odd-parity lemma and the Maxwell-counting analysis, and to write the
numerical code for the 3-cycle enumeration and the deployment paths.
All AI-assisted content was checked by the authors, who take full
responsibility for the content of this article.

\section*{Authors' contributions}

Y.S.\ identified the kirigami structures and their design processes,
fabricated the physical models, prepared the original figures, and
determined the porosities and expansion ratios from the models.
T.Y.\ conceived the research, developed the theoretical analysis, carried
out the numerical computations of the deployment paths and of the porosities
and magnification factors, and wrote the manuscript.
Both authors gave final approval for publication and agree to be held
accountable for the work performed herein.

\section*{Competing interests}

We declare we have no competing interests.

\section*{Funding}

This research received no specific grant from any funding agency.

\section*{Acknowledgements}

The authors thank the organisers of the SIS-13 Congress ``Symmetry: Art and
Science'' (Kolymbari, Crete, 22--29 August 2025) for the opportunity to present
early findings related to this work. We thank an anonymous referee for
suggesting the construction for $(3,12,12)$.

\bibliographystyle{plainnat}
\bibliography{refs}

\end{document}